\documentclass[10pt,twocolumn]{article}
\usepackage[a4paper,margin=1.8cm,columnsep=0.6cm]{geometry}
\usepackage[T1]{fontenc}
\usepackage{lmodern}
\usepackage{amsmath,amssymb}
\usepackage{graphicx}
\usepackage{booktabs}
\usepackage[font=small,labelfont=bf]{caption}
\usepackage{xcolor}
\newcommand{\CscanLaMin}{20.97~\AA}

\newcommand{\CscanIntro}{across a scan of $c$ that brackets the energy minima of the Y film and includes its estimated
stress-free interval}
\newcommand{\CscanText}{We relaxed both compositions at fixed $\ap=3.75$~\AA\ at eight values of $c$ from 19.85 to
20.85~\AA, and \LNO\ also at 21.00 and 21.15~\AA\ (Fig.~\ref{fig:cscan}). The scan brackets the PBE energy minimum of
every cell: 20.64~\AA\ (mixed) and 20.74~\AA\ (layered) for the Y film, and \CscanLaMin{} for \LNO\ in its untilted
cell. PBE overestimates
the relaxed $c$ of the Sm film by 0.28~\AA; if the same offset holds for the Y film, its stress-free $c$ is 20.36~\AA\
(mixed) to 20.46~\AA\ (layered). That transfer of the offset from Sm to Y is an assumption, and the grey band of
Fig.~\ref{fig:cscan} is an estimate; the PBE minima themselves are computed. Across the whole scan, which includes both
the estimated stress-free interval and the PBE minima, the Y film keeps a longer mean inner bond than \LNO\ at the same
$c$, by $+0.035$ to $+0.048$~\AA\ (mixed) and $+0.035$ to $+0.053$~\AA\ (layered), and a wider plane spacing, by
$+0.048$ to $+0.070$~\AA\ and $+0.043$ to $+0.076$~\AA; the contrast is smallest at the short end of the scan and grows
towards the minima. Against this untilted reference the extra length goes mostly into the outer apical bonds, whose
contrast is $+0.061$ to $+0.079$~\AA. The two observables of Sec.~\ref{sec:two} stay apart over the whole scan: in the layered arrangement the
two inner bonds of a bilayer differ by 0.085 to 0.105~\AA, and in the mixed arrangement the inner bonds of the two
columns by 0.010 to 0.032~\AA. On the production mesh used here the contrast at the reported $c$ is 0.003 to
0.004~\AA\ too large (Sec.~\ref{sec:robust}). The contrast is therefore not produced by holding the cell at the reported
$c$. Stresses here are derivatives of the energy in $c$; the stress printed at 40/320~Ry is about 4~GPa lower, a
basis-set error (for \LNO\ at $c=20.45$~\AA\ it rises by 3.9~GPa up to 80/640~Ry, and 60/480 and 80/640~Ry agree to
0.2~GPa).}
\newcommand{\LaTiltText}{The reference of this scan is \LNO\ in the untilted 12-atom cell on a $6\times6\times6$ mesh,
whereas the Y cells are tilted 24-atom cells on a $4\times4\times2$ mesh. To put the reference on the footing of the Y
cells we relaxed \LNO\ in the 24-atom cell with the inputs of the Y cells, started from the nearest tilted \LNO\ film
cell rescaled in $c$, at three values of $c$: 20.45~\AA, inside the estimated stress-free interval, 20.70~\AA, between
the two PBE minima of the Y film, and 20.85~\AA, the long end of the Y scan (crosses in Fig.~\ref{fig:cscan}a); three further cells, at 21.00, 21.15 and 21.30~\AA, follow the branch beyond the Y scan. At 20.45~\AA\ the tilt largely relaxes away, the in-plane Ni--O--Ni angle
going from 171.3$^\circ$ to 176.3$^\circ$; the three bond lengths of the reference change by less than 0.002~\AA, and
with them the contrast, which in the mean inner bond is $+0.038$~\AA\ (mixed) and $+0.037$~\AA\ (layered), against
$+0.039$ and $+0.038$~\AA. At 20.70~\AA\ the tilt stays, at 171.6$^\circ$. The mean inner bond of the reference is
0.003~\AA\ longer than in the untilted cell, its outer apical bond 0.013~\AA\ longer and its plane spacing 0.006~\AA\
shorter. The contrast in the mean inner bond is then $+0.041$~\AA\ (mixed) and $+0.043$~\AA\ (layered), against
$+0.044$ and $+0.046$~\AA; that in the outer bond is $+0.063$ and $+0.062$~\AA, against $+0.076$ and $+0.075$~\AA; and
that in the plane spacing is $+0.069$~\AA\ in both arrangements, against $+0.063$~\AA. At 20.85~\AA\ the tilt also
stays, at 170.4$^\circ$. This point is not an independent relaxation: its start, the relaxed cell of 20.87~\AA\
compressed by 0.02~\AA, already met the force threshold. Relaxed further, to forces below $10^{-4}$~Ry/bohr, the cell
keeps its tilt (171.1$^\circ$), and its inner bond, outer bond and plane spacing change by $+0.001$, $-0.004$ and
$+0.003$~\AA; the numbers at this $c$, which are those of the common threshold, carry an uncertainty of that size from
the reference, and one of the same kind, not computed, from the Y cells. There the mean inner bond of the reference is 0.001~\AA\
shorter than in the untilted cell, and the contrast in it is $+0.049$~\AA\ (mixed) and $+0.054$~\AA\ (layered), against
$+0.048$ and $+0.053$~\AA. The other two bonds depend on the reference. Its outer apical bond is 0.025~\AA\ longer and
its plane spacing 0.015~\AA\ shorter than in the untilted cell, so that the contrast in the outer bond falls from
$+0.077$ and $+0.070$~\AA\ to $+0.052$ and $+0.046$~\AA, and that in the plane spacing rises from $+0.070$ and
$+0.076$~\AA\ to $+0.085$ and $+0.091$~\AA. Most of the change in the outer bond and about a third of that in the plane
spacing is the tilt itself: at 20.87~\AA, where a tilted and an untilted 24-atom cell exist on one mesh, the tilt
changes the inner bond, the outer bond and the plane spacing by $+0.004$, $+0.020$ and $-0.005$~\AA. The remainder is
the cell and its mesh. What survives the choice of reference at all three values of $c$ is therefore the contrast in the mean
inner bond, to 0.003~\AA; how the extra thickness of the bilayer divides between the plane spacing and the outer bonds
at long $c$ depends on the reference cell, through its tilt and its mesh. \LaTiltMin{}}
\newcommand{\LaTiltMin}{The tilted \LNO\ branch reaches its energy minimum beyond the Y scan. Its energy is lowest at
21.15~\AA\ and 1.7~meV per formula unit higher at 21.30~\AA\ (Fig.~\ref{fig:cscan}b); a parabola through the three
longest cells puts the minimum at 21.20~\AA. The tilt grows along the branch, from 176.3$^\circ$ at 20.45~\AA\ to
168.0$^\circ$ at 21.30~\AA. The minimum lies 0.23~\AA\ above the \CscanLaMin{} of the untilted branch, which is thus not
the PBE minimum of \LNO\ at this $\ap$; the two branches are computed in different cells and on different meshes, so
part of the 0.23~\AA\ may be the mesh and not the tilt. Against the tilted branch the PBE minima of the Y film are
0.46~\AA\ (layered) and 0.56~\AA\ (mixed) shorter than that of \LNO. The minimum also lies 0.33~\AA\ above the measured
$c$ of the Osada La film, 20.87~\AA, an offset close to the 0.28~\AA\ of the Sm film. With 0.33~\AA\ in place of
0.28~\AA\ the estimated stress-free interval of the Y film would be 20.31 to 20.41~\AA, still inside the scan.}
\newcommand{\CscanFigure}{\begin{figure}[!tb]
\centering
\includegraphics[width=\linewidth]{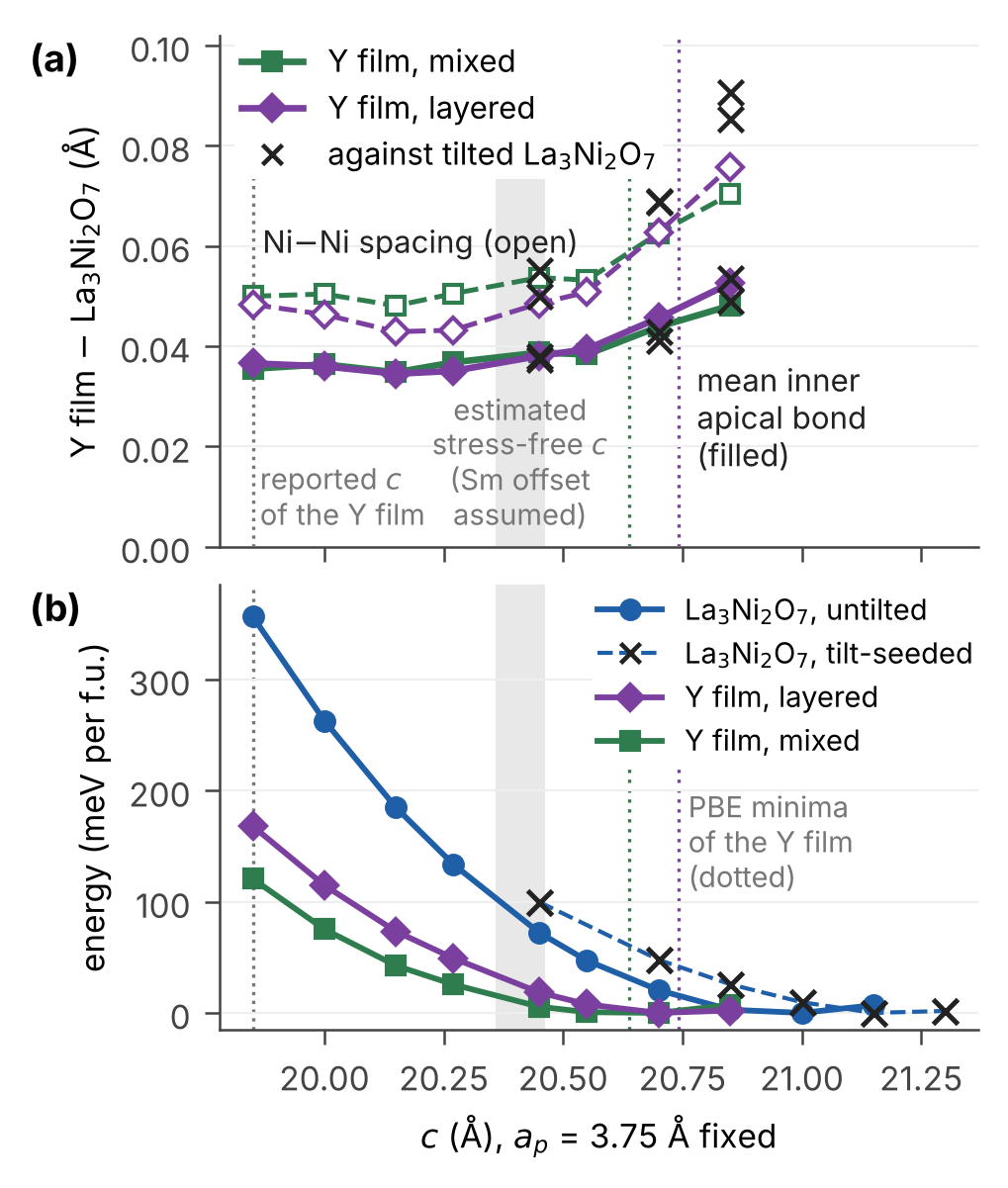}
\caption{The contrast along $c$. Both compositions relaxed at fixed $\ap=3.75$~\AA\ and eight values of $c$, \LNO\ also
at 21.00 and 21.15~\AA\ (PBE, production mesh; \LNO\ in the 12-atom untilted cell, the Y film in the 24-atom tilted cell).
(a) Y film minus \LNO\ at the same $c$: mean inner apical bond (filled) and Ni--Ni plane spacing (open), mixed and
layered arrangement. Crosses: the same four differences against \LNO\ relaxed in the 24-atom cell seeded with the
tilt, on the mesh of the Y cells, at 20.45, 20.70 and 20.85~\AA; for the inner bond they lie within 0.003~\AA\ of
the symbols. (b) Energy per formula unit relative to the lowest point of each cell. Dashed with crosses: \LNO\ in the tilt-seeded 24-atom cells, relative to its own lowest point, at 21.15~\AA\ (its minimum is at 21.20~\AA); its mesh differs from that of the untilted cell, so the two \LNO\ curves are not on one energy scale. Black dotted line: the
reported $c$ of the Y film. Coloured dotted lines: the PBE energy minima of the Y film, mixed and layered. Grey band:
the estimated stress-free $c$ of the Y film, 20.36 to 20.46~\AA, the PBE minima less the PBE offset of 0.28~\AA\ found
for the Sm film, on the assumption that the offset transfers to Y. Script: \texttt{analysis/cscan\_fig.py}.}
\label{fig:cscan}
\end{figure}}
\newcommand{\CscanConcl}{persists across a scan of $c$ that brackets the energy minima of the Y film and includes its
estimated stress-free interval,}
\newcommand{\CscanLimit}{The stress-free $c$ of the Y film is estimated: its PBE minima are computed, but the shift to the
stress-free value assumes that the PBE offset found for the Sm film transfers to Y. The \LNO\ reference of the scan is
untilted; a tilt-seeded reference was computed at three values of $c$ only, where it leaves the contrast in the mean
inner bond unchanged within 0.003~\AA\ but changes the contrasts in the outer bond and the plane spacing at the long end by 0.025 and 0.015~\AA\ (0.021 and 0.012~\AA\ with that reference relaxed to tighter forces); the energy minimum of the tilted \LNO\ branch, 21.20~\AA, comes from another cell and mesh than the 20.97~\AA\ of the untilted one, so the 0.23~\AA\ between them is not the effect of the tilt alone.}
\newcommand{\LaTiltLayers}{ The same holds with \LNO\ on its tilted branch (24-atom cells at 20.45, 20.70 and 20.85~\AA,
Sec.~\ref{sec:caxis}): between the longest and the shortest of these its block does not shorten at all, it thickens by 0.006~\AA\ as
the tilt relaxes, and the block of the Y film is 0.14 to 0.16~\AA\ thinner than it.}
\newcommand{\BulkTiltNote}{ Bulk at ambient pressure is tilted (Sec.~\ref{sec:bg_struct}), so the ambient end of
this comparison is a reference cell and not the ambient structure. A pair of 24-atom cells at the measured ambient
lattice, relaxed from a tilted and from a flat start with one mesh ($4\times4\times2$;
\texttt{analysis/bulk\_tilt.py}), gives the effect of the tilt there. It lowers the energy by 39~meV per formula unit,
bends the Ni--O--Ni bond through the inner apical oxygen to 167.6$^\circ$, lengthens the inner apical bond by
0.003~\AA, brings the two Ni planes 0.018~\AA\ closer, and makes the block 0.013~\AA\ thinner and the bilayer thicker
by as much. Added to the ambient reference cell, these differences raise the bilayer share of the compression to
18~GPa from 87\% to 91\% and leave the shortening of the inner bond at 0.04~\AA. The estimate combines two cells and
two meshes, whose untilted structures differ by 0.010~\AA\ in the block, so it gives the direction and the size of the
effect and not its last digit: leaving out the tilt does not overstate the share that pressure puts into the bilayer.}
\newcommand{\BulkTiltLimit}{The bulk cells at the lattices of 0 and 18~GPa are untilted, although bulk at ambient
pressure is tilted, so the 87\% share and the 0.04~\AA\ quoted for bulk compression are those of untilted reference
cells; the tilt at the ambient end enters only as an estimate from a second pair of cells on another mesh (91\%, with
the 0.04~\AA\ unchanged; Sec.~\ref{sec:control}).}
\newcommand{\CscanArch}{, and the $c$ scan of Fig.~\ref{fig:cscan}}

\newcommand{\AFMText}{Antiparallel order does not remove the contrast either (Table~\ref{tab:robust}, lower part).
From the A-type start \LNO\ at the Y lattice returns to the non-magnetic state in its first step; from the G-type start
it keeps 0.19~$\mu_B$ per Ni, within 1~meV per formula unit of the non-magnetic state, and its inner bond and plane
spacing lengthen by 0.0015 and 0.003~\AA. The Y film keeps the order it is started in, and G-type is its lowest state in
both arrangements: 19~meV per formula unit below its non-magnetic relaxation in the mixed cell, with 0.63 and
0.30~$\mu_B$ on the Ni whose outer oxygen has La and Y beyond it, and 18~meV below in the layered cell, with 0.32 and
0.51~$\mu_B$ on the Ni next to the Y and to the La layer. The A-type states lie 4 (mixed) and 16~meV (layered) below
non-magnetic, the first level with the ferromagnetic state. The moments are soft, since the ferromagnetic and the A-type
state of the mixed cell put the larger moment on different columns, but every ordered state lengthens the mean inner
bond of the film, by 0.003 to 0.010~\AA, and its plane spacing, by 0.005 to 0.017~\AA, while \LNO\ changes by at most 0.0015 and
0.003~\AA. Against \LNO\
relaxed from the same start, the contrast in the mean inner bond grows from $+0.034$ to between $+0.038$ and
$+0.041$~\AA\ (mixed) and from $+0.035$ to between $+0.041$ and $+0.044$~\AA\ (layered), and in the plane spacing from
$+0.047$ and $+0.045$ to between $+0.052$ and $+0.059$~\AA; part of the added length comes from the outer bonds, whose
contrast in the layered cell falls from $+0.066$ to $+0.057$~\AA\ in the G-type state. The order leaves the second
observable where it was: the two inner bonds of the layered cell differ by 0.085~\AA\ without order and by 0.088~\AA\ in
both antiferromagnetic states, and those of the two columns of the mixed cell by 0.007 to 0.015~\AA\ in all four states
(production mesh).}
\newcommand{\AFMLimit}{the magnetic checks are plain PBE on the production mesh; in them \LNO\ is non-magnetic or
nearly so (0.19~$\mu_B$ from the G-type start), and every ordered state of the Y film has a contrast larger by 0.003 to
0.009~\AA\ in the mean inner bond.}

\newcommand{\ConvText}{Table~\ref{tab:struct}, Fig.~\ref{fig:one}b and the upper part of Table~\ref{tab:robust} use
converged meshes ($6\times6\times3$ for 24-atom and $9\times9\times9$ for 12-atom cells, forces below
$10^{-4}$~Ry/bohr); $8\times8\times4$ and $12\times12\times12$ change the bonds by at most 0.001~\AA. The
production meshes ($4\times4\times2$, $6\times6\times6$) leave the inner bond 0.006~\AA\ short in \LNO\ and
0.002 to 0.003~\AA\ short in the tilted Y film, and so overstate its contrast by 0.003 to 0.004~\AA\ (inner) and 0.007
to 0.009~\AA\ (Ni--Ni). The series, the $c$ scan and the checks below compare cells on equal production
meshes. There a 24-atom \LNO\ cell relaxed without symmetry, from the tilted Y-film cell with Y replaced by
La and each atom displaced at random by 0.01~\AA, returns to nearly untilted octahedra within 0.002~\AA\ of
the 12-atom reference; and forces below $10^{-4}$~Ry/bohr or 50/400~Ry change the contrast by less than
0.001~\AA.}
\newcommand{\PseudoText}{
With one family of potentials, pslibrary 1.0.0 PAW \cite{pslibrary} generated with ld1.x for every element in PBE and
in PBEsol, the contrast at the Y lattice (production mesh, 50/400~Ry) is $+0.035$~\AA\ in the mean inner bond and
$+0.044$ to $+0.046$~\AA\ in the plane spacing in PBE, and $+0.031$ to $+0.032$~\AA\ and $+0.036$ to $+0.043$~\AA\ in
PBEsol (both arrangements). Forces below $10^{-4}$~Ry/bohr and 75/600~Ry change the mixed PBE values by at most
0.001~\AA. A consistent set thus changes the contrast by at most 0.007~\AA\ in either functional, and the two inner
bonds of the layered cell by at most 0.007~\AA\ in PBE (1.927 and 2.005~\AA).}
\newcommand{\PseudoLimit}{The check with one consistent family of potentials covers the Y lattice; the comparisons
along the lanthanide series use the mixed families of the production set (Sec.~\ref{sec:robust}).}
\usepackage[numbers,sort&compress]{natbib}
\renewcommand{\BibitemShut}[1]{\unskip\csname bibitem#1\endcsname}
\usepackage[colorlinks=true,allcolors=blue]{hyperref}
\graphicspath{{figs/}{../figs/}}
\newcommand{\Tc}{T_{\mathrm{c}}}
\newcommand{\ap}{a_{\mathrm{p}}}
\newcommand{\dz}{d_{z^2}}
\newcommand{\dx}{d_{x^2-y^2}}
\newcommand{\LNO}{La$_3$Ni$_2$O$_7$}
\newcommand{\SLAO}{SrLaAlO$_4$}
\newcommand{\LLN}{La$_2Ln$Ni$_2$O$_7$}
\newcommand{\no}{n.o.}
\renewcommand{\thesection}{\Roman{section}}
\renewcommand{\thesubsection}{\Alph{subsection}}
\renewcommand{\thetable}{\Roman{table}}
\makeatletter\renewcommand{\p@subsection}{\thesection.}\makeatother
\title{\bf Same lattice constants, different bilayer:\\ chemical and physical pressure in \LLN\ films}
\author{Po-Shen Hsin\\[3pt]
{\normalsize\itshape Department of Mathematics, King's College London, Strand, London WC2R 2LS, UK}\\
{\normalsize\texttt{po-shen.hsin@kcl.ac.uk}}}
\date{\normalsize 15 December 2026}

\begin{document}
\makeatletter\immediate\write\@auxout{\string\citation{apsrev42Control}}\makeatother
\twocolumn[
\maketitle
\vspace{-2.2em}
\begin{quote}\small
Bilayer nickelates under pressure, strain and substitution are compared through their lattice constants, which
assumes that the lattice fixes the bilayer. A La$_2$YNi$_2$O$_7$ film on \SLAO\ has nearly the lattice constants of
bulk \LNO\ at 18~GPa, where superconductivity sets in at 83~K, yet shows no onset. Computing both from first
principles at the same imposed lattice constants, we find that Y, mixed with La in the rock-salt layers, makes the
rock-salt block 0.137~\AA\ thinner than in \LNO\ and the bilayer thicker by as much, so that the mean inner apical
Ni--O bond, which joins the two NiO$_2$ planes, is 0.032~\AA\ longer. By contrast, more than 90\% of a compression of
the out-of-plane lattice constant $c$ at fixed in-plane lattice constant goes into the bilayer, in either
composition. The bond contrast is 0.029 to 0.033~\AA\ in the converged non-magnetic calculations, 0.031 to
0.044~\AA\ in checks of functional, pseudopotentials and magnetic order, and persists across a scan of $c$. The
cation arrangement shows in a separate observable: the two inner bonds of one Ni--O--Ni column differ by 0.088~\AA\
when Y collects in one rock-salt layer. The least secure input is the measured $c$ of the Y film. The calculation
does not show that the longer bond causes the missing onset, and no lattice variable carries an onset threshold from
one sample series to another; a calibrated interlayer exchange classifies held-out series better, without a
universal threshold.
\end{quote}
\vspace{1em}
]

\section{Introduction}

Pressure raises the onset of superconductivity in bulk \LNO\ to about 80~K \cite{sun2023,wang2024},
and compressive strain from a \SLAO\ substrate gives films with onsets of 30 to 63~K at ambient pressure
\cite{ko2025,zhou2025,zhou2026}. To connect these routes with each other and with chemical
substitution, samples are compared through their lattice constants. Strain of 2\% and 15~GPa give a
comparable in-plane lattice and interlayer exchange, the magnetic coupling between the two NiO$_2$ planes of a bilayer \cite{yi2025}, and strain sets the tilt of the NiO$_6$ octahedra and the pairing strength of a film \cite{bheemavarapu2025}; the in-plane lattice has been proposed as the
tuning parameter \cite{wang2026jt}; a shorter out-of-plane lattice constant $c$ has been read as a stronger interlayer coupling and a higher superconducting transition temperature $\Tc$ in the Nd-substituted series \cite{qiu2025,chen2026map}; and in films on \SLAO\ a larger ratio $c/a$ of the out-of-plane to the in-plane lattice constant at ambient pressure goes with a higher $\Tc$ under pressure \cite{osada2026}. Each such rule
assumes that the lattice constants fix the bilayer, the pair of NiO$_2$ planes joined through a shared oxygen that is the structural unit of these compounds.

\begin{figure*}[t]
\centering
\includegraphics[width=0.92\linewidth]{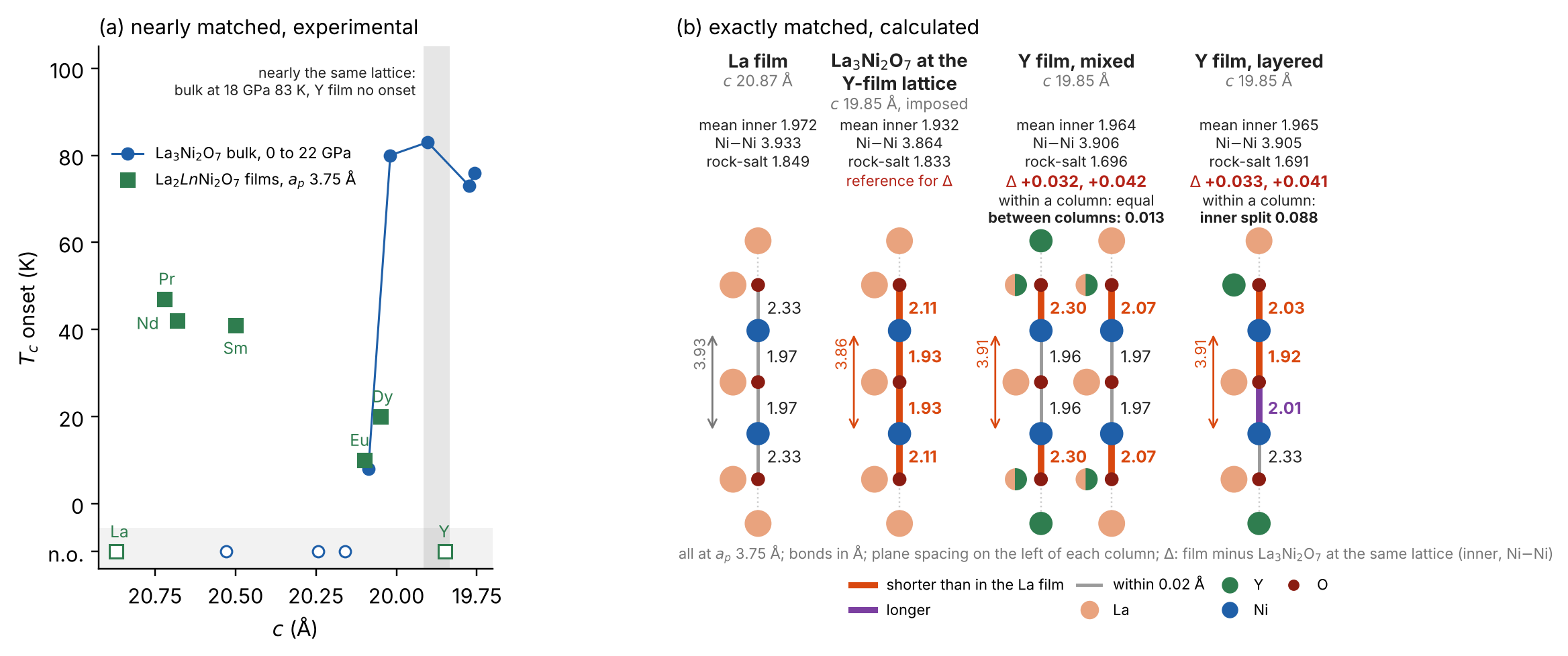}
\caption{Same lattice, different bilayer. (a) Nearly matched, experimental: measured onset against $c$
for bulk \LNO\ under pressure \cite{li2025nsr,sun2023} and for the \LLN\ films on \SLAO\
\cite{osada2026}. Open symbols in the shaded strip (n.o.): no onset observed down to the lowest
temperature measured, which is not a measured 0~K. The bulk points at 8.4 and 10.6~GPa (no onset and 8~K) follow one
of five resistance runs of Ref.~\cite{li2025nsr}; two other runs have onsets of 51 to 74~K there
(Sec.~\ref{sec:set}). Grey band: bulk at 18~GPa and the Y film have nearly
the same measured lattice constants (3.733 and 19.90~\AA\ against 3.75 and 19.85~\AA). (b) Exactly
matched, calculated: bonds of single bilayer columns, all at $\ap=3.75$~\AA: the Osada La film
($c=20.87$~\AA); \LNO\ at the imposed lattice of the Y film; and the Y film with La and Y mixed in each
rock-salt layer (the two inequivalent columns, Y or La beyond the outer oxygen) or layered (both Y in one
rock-salt layer). Above each structure: the cell means of the inner apical bond and of the Ni--Ni spacing, the
rock-salt block (the distance along $c$ between the outer apical oxygen planes of neighbouring bilayers) and, in red,
the matched-lattice contrast $\Delta$, film minus \LNO\ at the same lattice. Below it, the second observable, the split
between the two inner bonds of one column: it is zero in the mixed cell, whose inner bonds differ only between its two
inequivalent columns, and 0.088~\AA\ in the layered cell. Each column shows one Ni pair; Table~\ref{tab:struct}
gives both columns and means. Coloured bonds: shorter or longer than in the Osada La film by more than 0.02~\AA. Left
of each column: Ni--Ni spacing across the bilayer. Films are tilted 24-atom cells; \LNO\ does not tilt at this
lattice (bulk at 18~GPa has 1.93 and 2.13~\AA). The contrast in the mean inner bond tests compression; the split
within one column tests the arrangement (Sec.~\ref{sec:two}).}
\label{fig:one}
\end{figure*}

Whether they do is a question of where a contraction of $c$ goes. Half of the $c$ axis holds one bilayer, from the
outer apical oxygen of one NiO$_2$ plane to that of the other, and one rock-salt block, the two lanthanide--oxygen layers that separate it from the next bilayer (Fig.~\ref{fig:one}b). The apical oxygens of a Ni are the two above and below it along $c$: the inner one is shared by the two planes of the bilayer, and the outer one faces the rock-salt block.
Pressure compresses mainly the bilayer: in our reference calculations of bulk \LNO\ without octahedral tilt, at the
lattices measured at 0 and 18~GPa, 87\% of the shortening of $c$ lies in it (an estimated 91\% once the tilt of
the ambient structure is included, Sec.~\ref{sec:control}),
and the inner apical Ni--O bond, which couples the two planes, is shorter by 0.04~\AA. A small ion on the rock-salt
site sits in the other part. It could shorten $c$ by thinning the block that holds it, and leave the bilayer less
compressed than pressure would at the same lattice constants. Two samples with the same lattice constants would then
have different bilayers.

The \LLN\ films of Osada \emph{et al.}\ \cite{osada2026}, with $Ln$ = Pr, Nd, Sm, Eu, Dy or Y, pose exactly this case. On \SLAO\ the in-plane lattice constant $\ap$, the distance between neighbouring Ni in a plane, is fixed at 3.75~\AA, and a smaller lanthanide shortens $c$ from 20.87~\AA\ (La) to 19.85~\AA\ (Y). The Y film
therefore has almost the lattice of bulk \LNO\ at 18~GPa (3.733 and 19.90~\AA), where the onset is 83~K, and no
onset is observed in it (Fig.~\ref{fig:one}a). Along the series the onset is 47, 42 and 41~K for Pr, Nd and Sm and
10 and 20~K for Eu and Dy. No onset is observed in the La film of this series either, which Osada \emph{et al.}\
attribute to the control of the La/Ni ratio; La films grown elsewhere have onsets of 30 to 63~K. For bulk crystals,
calculations have found that chemical and external pressure act differently \cite{geisler2024,zhang2023}, while
experiments under pressure find a higher $\Tc$ with part of the La replaced by Nd or Sm \cite{qiu2025,li2025sm} (see
also Refs.~\cite{pan2024,chen2026nd,zhou2026ins}). What a small ion does inside a film at a fixed in-plane lattice,
and whether it differs from pressure at the same lattice constants, is not known.

Answering that needs a separation of variables that earlier calculations did not make. Calculations of rare-earth
bilayer nickelates under pressure and along the rare-earth series \cite{geisler2024,zhang2023,pan2024,chen2026nd}
follow each compound on its own lattice, so that composition and lattice change together; strain and pressure series
of \LNO\ \cite{yi2025,bheemavarapu2025,wang2026jt} change the lattice at one composition. We hold \LNO\ and \LLN\ at
the \emph{identical} imposed $(\ap,c)$, so that the composition is the only difference (Sec.~\ref{sec:bg_constraint}),
and follow the contraction layer by layer and bond by bond. The answer is the picture above: \LNO\ compresses its bilayer, and the Y film has a thinner rock-salt block and a thicker bilayer, in which one outer apical bond is short and
the inner bonds stay long. That leaves two observables for experiment, the mean
inner bond, which tests compression, and the difference between the two inner bonds of one bilayer, which tests how
the ions are arranged.

Three statements need to be kept apart. Bulk under pressure and the Y film have nearly the same \emph{measured}
lattice constants (experimentally, nearly matched). The two calculations that we compare have \emph{identical
imposed} lattice constants (computationally, exactly matched). Whether the calculated Y film is the real one depends
on whether its measured $c$ is the $c$ of a stoichiometric La$_2$YNi$_2$O$_7$ bilayer, and that is uncertain: it
lies 0.42~\AA\ below the trend of the La to Sm films, and holding a stoichiometric cell there costs a stress of about
4.5~GPa along $c$. We therefore relax both compositions \CscanIntro{}: the contrast in the mean inner bond stays between
0.035 and 0.053~\AA\ against \LNO\ without octahedral tilt (on the $k$-point mesh of the production runs, Sec.~\ref{sec:dft}), and changes by 0.003~\AA\ at most against a \LNO\ cell started with the tilt at the three values of $c$ where we computed one (Sec.~\ref{sec:caxis}).

Section~\ref{sec:background} gives the background for readers who know many-body theory but not these materials, and
Sec.~\ref{sec:method} the methods. The structural comparison is the result of
the paper (Secs.~\ref{sec:struct} to \ref{sec:fill}). It does not show
that the difference in local geometry is why the Y film has no onset, and we keep the two questions apart.
Section~\ref{sec:onsets} is a secondary test of a different kind: whether a lattice variable, or an interlayer
exchange calibrated on resonant inelastic x-ray scattering (RIXS), carries a threshold for an onset of 30~K or more from one series of samples to another.
No lattice variable does. The exchange, once the octahedral tilt is included, classifies held-out series better than
the in-plane lattice constant on this data set, but it does not identify a universal threshold. These are statements
about simple classifiers on heterogeneous data and not consequences of the structural result; the tables for each held-out series, the construction of the exchange and the recorded forecasts
are in the Supplemental Material. Section~\ref{sec:tests} orders the measurements that would test the structural
prediction.

\section{Theoretical background}\label{sec:background}

This section collects what the rest of the paper takes for granted, for a reader who knows many-body theory but not
these materials. None of it is new. Three items are used throughout: the layer identity of Eq.~(\ref{eq:layers}), the
distinction between the mean and the difference of the two inner bonds (Sec.~\ref{sec:bg_bond}), and the
matched-lattice contrast of Eq.~(\ref{eq:contrast}). Each symbol is explained where it first appears, and those used throughout are collected again at the end of the section.

\subsection{The bilayer as a structural unit}\label{sec:bg_struct}

\LNO\ is the $n=2$ member of the Ruddlesden--Popper series $A_{n+1}B_n$O$_{3n+1}$ \cite{rp1958}, with $A$ a large cation (here La or $Ln$) and $B$ a transition metal (here Ni). Two NiO$_2$ planes,
joined through a shared apical oxygen, form a bilayer. Consecutive bilayers are separated by a rock-salt block of two
$A$O layers and shifted by $(\ap/2,\ap/2)$ in the plane, so that the conventional cell holds two bilayers and two
blocks along $c$ (Fig.~\ref{fig:one}b). Each Ni has four oxygens in its plane and two apical ones: the \emph{inner}
apical oxygen, shared with the other Ni of the bilayer, and the \emph{outer} apical oxygen, which faces the rock-salt
block and has an $A$ ion beyond it along $c$. Of the three $A$ sites per formula unit, one lies between the two planes
and two in the rock-salt block. The NiO$_6$ octahedra can rotate cooperatively. The pattern considered here is
$a^-a^-c^0$ in Glazer's notation \cite{glazer1972} (equal rotations about the two in-plane axes, opposite in successive octahedra along each axis, and none about $c$), a rotation about an in-plane diagonal that bends the
Ni--O--Ni bonds away from 180$^\circ$.

Three facts about this structure recur below. First, the tilt is not fixed. Bulk \LNO\ is tilted at ambient pressure
and loses the tilt under pressure, and superconductivity appears in the untilted phase, above about 14~GPa
\cite{sun2023}; La$_2$PrNi$_2$O$_7$ becomes tetragonal above about 10~GPa \cite{wang2024}. The tilt therefore has to be
relaxed along with the bonds, and the structural contrast is computed with and without it
(Sec.~\ref{sec:robust}). Second, the stacking is not unique. Crystals of the same composition have been found in which
single layers and trilayers of octahedra alternate in place of bilayers \cite{chen2024poly,puphal2024}, so a sample can
contain more than one stacking sequence, and its $c$ is then not the $c$ of a bilayer cell; this is one of the readings
of the short $c$ of the Y film in Sec.~\ref{sec:caxis}. Third, the films are thin and coherently strained: those of
Ref.~\cite{zhou2025} are three unit cells thick, with the NiO$_2$ planes compressed by about 2\% relative to bulk and a
tetragonal metric. A tetragonal metric does not exclude tilted octahedra, and for a film so thin the positions of the
atoms within the cell are known far less well than its lattice constants (Sec.~\ref{sec:bg_routes}).

Along $c$, half of the conventional cell is the sum of one bilayer and one block,
\begin{equation}
\tfrac12 c=t_{\rm B}+t_{\rm RS},\qquad t_{\rm B}=2\,(z_{\rm in}+z_{\rm out}),
\label{eq:layers}
\end{equation}
where $t_{\rm B}$ is the thickness of the bilayer, between its two planes of outer apical oxygens, $t_{\rm RS}$ is the thickness of the rock-salt block, between the outer apical oxygen planes of neighbouring bilayers, and $z_{\rm in}$ and $z_{\rm out}$ are the projections on $c$ of the bonds from a Ni to its inner and its outer
apical oxygen, averaged over the Ni of the cell, so that $2z_{\rm in}$ is the Ni--Ni spacing across the bilayer.
Equation~(\ref{eq:layers}) is an identity. Its physical content lies in how a change of $c$ divides between its two
terms.

Two springs in series give a useful picture of that division. Let the bilayer and the block have natural thicknesses
$t^0_{\rm B}$ and $t^0_{\rm RS}$ and stiffnesses $k_{\rm B}$ and $k_{\rm RS}$. At fixed $c$ the forces on the two
balance, and
\begin{equation}
t_{\rm B}=t^0_{\rm B}+\frac{k_{\rm RS}}{k_{\rm B}+k_{\rm RS}}\Big(\tfrac12 c-t^0_{\rm B}-t^0_{\rm RS}\Big).
\label{eq:springs}
\end{equation}
An imposed contraction of $c$ and a stress along $c$, applied to one composition, divide in the same ratio,
$k_{\rm RS}:k_{\rm B}$ for the bilayer against the block. A smaller ion on the rock-salt site acts differently. It
lowers $t^0_{\rm RS}$, the natural thickness of the block that holds it, and at the same $c$ the bilayer is then
thicker, by $k_{\rm RS}/(k_{\rm B}+k_{\rm RS})$ times that change. Two samples with the same $c$ and different
compositions can therefore have different bilayers, and how different is a property of the relaxed structures. The
calculations of Sec.~\ref{sec:struct} do not assume Eq.~(\ref{eq:springs}). They find the division directly
(Sec.~\ref{sec:control}), and within the bilayer they resolve which bond takes it.

\subsection{Electrons on the bilayer}\label{sec:bg_model}

With La$^{3+}$ and O$^{2-}$ the nickel is Ni$^{2.5+}$, with 7.5 electrons in its $3d$ shell ($3d^{7.5}$). The octahedron of oxygens splits the five $3d$ orbitals into three lower ones, called $t_{2g}$, and two upper ones, called $e_g$: the $t_{2g}$ shell is full, and the two $e_g$ orbitals hold 1.5 electrons per Ni. The $e_g$ orbitals are $\dx$, whose lobes point to the four oxygens of the plane, and $\dz$, whose lobes point along $c$ to the two apical oxygens. The $\dx$ orbital forms a two-dimensional band through the oxygens of its plane. The $\dz$ orbitals of the two planes couple through the $2p_z$ orbital of the inner apical oxygen, with an effective hopping $t_\perp$ that splits them into a bonding and an antibonding band.
Downfolded onto the $e_g$ orbitals, the low-energy problem is a bilayer two-orbital Hubbard model
\cite{luo2023,zhang2023dimer,sakakibara2024},
\begin{equation}
H=\sum_{\mathbf k\sigma}c^\dagger_{\mathbf k\sigma}\,h(\mathbf k)\,c_{\mathbf k\sigma}+\sum_i H^{\rm K}_i,
\label{eq:model}
\end{equation}
where $c_{\mathbf k\sigma}$ collects the annihilation operators of the $\dx$ and $\dz$ orbitals of the two planes at in-plane momentum $\mathbf k$ and spin $\sigma$ (this operator appears only here; everywhere else $c$ is the lattice constant), $h(\mathbf k)$ is a $4\times4$
hopping matrix whose largest interlayer element is $t_\perp$, and $H^{\rm K}_i$ is the Kanamori interaction
\cite{kanamori1963} on Ni site $i$, with intra- and inter-orbital repulsions $U$ and $U'$ and Hund's coupling
$J_{\rm H}$. In density-functional theory (DFT) its Fermi surface has two electron-like sheets of mixed orbital character and a hole-like sheet from
the bonding $\dz$ band \cite{luo2023}. At strong coupling, with close to one electron per Ni in $\dz$, the $\dz$ spins
of the two planes are coupled antiferromagnetically by superexchange through the inner apical oxygen
\cite{anderson1959},
\begin{equation}
J_\perp\simeq4t_\perp^2/U,
\label{eq:jperp}
\end{equation}
and Hund's coupling ties the $\dx$ electrons, near quarter filling, to these interlayer singlets \cite{yang2023ivb}.
Treatments of Eq.~(\ref{eq:model}) from weak and from strong coupling find interlayer $s_\pm$ pairing, an $s$-wave gap with opposite signs on the bonding and antibonding sheets, in which the interlayer coupling sets the pairing scale
\cite{yang2023spm,sakakibara2024,shen2023,yang2023ivb,lu2024,lechermann2023,zhang2023}.

Two properties of the real material qualify Eq.~(\ref{eq:model}), and both shape the methods of this paper. The
first is the oxygen. Nickel in so high a formal valence has a small charge-transfer energy in the classification of
Zaanen, Sawatzky and Allen \cite{zsa1985}, and x-ray absorption and RIXS find
the oxygen $2p$ states among the low-energy degrees of freedom of \LNO\ \cite{chen2024rixs}. The $e_g$ orbitals of
Eq.~(\ref{eq:model}) are then Wannier functions with weight on the oxygens around each Ni. A filling assigned to them
is an effective filling, which is how Sec.~\ref{sec:wannier} defines $n_x$ and $n_z$, the numbers of electrons per Ni in $\dx$ and in $\dz$, and where the oxygen matters
most, in the exchange through the inner apical oxygen, we keep the oxygens explicitly (Sec.~\ref{sec:mexchange}). The
second is magnetism. Bulk \LNO\ at ambient pressure has a spin-density wave with an in-plane wave vector near
$(\tfrac14,\tfrac14)$ in units of $2\pi/\ap$, and the spin excitations seen by RIXS are described by an interlayer
exchange much larger than the in-plane ones \cite{chen2024rixs}; in films the same excitations change with strain
\cite{zhong2025}. These measurements give the ratios of $J_\perp$ on which the exchange of the secondary analysis is
calibrated (Sec.~\ref{sec:mexchange}), and they are the reason to ask whether magnetic order changes the structural
result (Sec.~\ref{sec:robust}).

This paper computes no $\Tc$ and uses none of these models to predict one. It needs from them only the parameters
through which the geometry of the bilayer enters the low-energy problem: $t_\perp$ and $J_\perp$ through the inner
apical bond; the in-plane hoppings through $\ap$ and the in-plane Ni--O--Ni angle, which the tilt bends; and the
splitting of the two $e_g$ levels, which sets the filling $n_x$ of $\dx$, through the shape of the octahedron. The
first is the subject of Secs.~\ref{sec:struct} and \ref{sec:planes}, the last of Sec.~\ref{sec:fill}.

\subsection{Why the inner apical bond}\label{sec:bg_bond}

The interlayer coupling runs through one oxygen. With that oxygen kept explicitly, $t_\perp\simeq V_1V_2/\Delta_{pd}$, where $V_1$ and $V_2$ are the hoppings between the $\dz$ orbital of each Ni and the $p_z$ orbital of the
inner oxygen and $\Delta_{pd}$ is the charge-transfer energy, the cost of moving an electron from that oxygen to a Ni (the subscript keeps it apart from the contrast $\Delta$ of Eq.~(\ref{eq:contrast})), and $J_\perp$ is of fourth order in these hoppings. In the canonical tight-binding scaling the hopping $V_{pd\sigma}$ between a $d$ and a $p$ orbital that point at each other along a bond falls with the Ni--O distance $d$ as $V_{pd\sigma}\propto d^{-7/2}$ \cite{slaterkoster1954,harrison1980}, so that at fixed $\Delta_{pd}$ and $U$
\begin{equation}
\frac{\delta t_\perp}{t_\perp}\simeq-\frac72\Big(\frac{\delta d_1}{d_1}+\frac{\delta d_2}{d_2}\Big),\qquad
\frac{\delta J_\perp}{J_\perp}\simeq2\,\frac{\delta t_\perp}{t_\perp},
\label{eq:scaling}
\end{equation}
with $d_1$ and $d_2$ the lengths of the two inner bonds of one bilayer and $\delta$ a small change of the quantity that follows it. Two consequences organise the structural part of the paper.
First, to linear order the coupling depends on the two inner bonds only through their mean, a relative change
$\epsilon$ of which changes $t_\perp$ by $-7\epsilon$ and $J_\perp$ by $-14\epsilon$; a few hundredths of an
\aa ngstr\"om in the mean inner bond is, on this scaling, tens of percent in $J_\perp$, which is why bonds are compared
here to a few thousandths of an \aa ngstr\"om. Second, the split between $d_1$ and $d_2$ enters the coupling only at
second order, but it makes the two Ni of a bilayer inequivalent, and their levels and fillings differ already at first
order in it (Sec.~\ref{sec:planes}). The mean and the split are thus two different observables, and Sec.~\ref{sec:two}
treats them so. The exponents are those of a generic scaling law and not of these materials, and $\Delta_{pd}$ moves with the structure as well, so Eq.~(\ref{eq:scaling}) measures sensitivity and is not an estimate. The exchanges of the
secondary part of the paper (Sec.~\ref{sec:exchange}) do not use it; they keep the oxygens explicitly, with the
hoppings and levels of each relaxed cell.

That an apical distance, and not the lattice constants, carries the dependence on the material has a precedent in the
cuprates, where the position and the energy of the apical oxygen correlate with the highest $\Tc$ of each family
\cite{ohta1991,pavarini2001}. There the apical oxygen acts on the electrons of a single plane. In the
bilayer nickelates the inner apical oxygen is itself the bridge of the interlayer coupling, so the dependence is more
direct, and the question of whether two samples have the same inner bond comes before any comparison of their $\Tc$.
Section~\ref{sec:struct} answers it for two compositions at one lattice.

\subsection{Pressure, strain and chemical pressure}\label{sec:bg_routes}

Three operations are used to shorten the bonds of the bilayer, and they differ in what they hold fixed and in what can
be measured afterwards. \emph{Hydrostatic pressure} acts on a bulk crystal in a pressure cell and shrinks $\ap$ and $c$
together. Diffraction under pressure gives the lattice constants and, where the data allow a refinement, the positions
of the atoms; the lattice constants of bulk \LNO\ under pressure used here come from such measurements
\cite{li2025nsr,sun2023}. \emph{Epitaxial strain}
acts on a film grown on a substrate of different in-plane lattice: $\ap$ is that of the substrate, and $c$ is free and
responds elastically. For a film, $c$ follows from the positions of the 00$\ell$ reflections (Bragg reflections with momentum transfer along $c$ and integer index $\ell$, written 006, 0010 and so on) and $\ap$ from a
reciprocal-space map \cite{zhou2025}, while bond lengths inside the cell need either the intensities of many
reflections or imaging at atomic resolution, and are rarely reported. \emph{Substitution} of La by a smaller
lanthanide or by Y, ions of the same valence and smaller radius \cite{shannon1976}, shrinks the cell with no external
force, which is why it is called chemical pressure. In bulk crystals under pressure it raises $\Tc$
\cite{qiu2025,li2025sm}; in films on \SLAO\ it shortens $c$ at a fixed $\ap$ \cite{osada2026}.

The name chemical pressure states an assumption: that a smaller ion acts on the active layer as a stress would. In the
picture of Eq.~(\ref{eq:springs}) this holds when the ion sits in the unit whose compression matters, and fails when it
sits in the neighbouring one, whose natural thickness it lowers. In the bilayer nickelates the small ion prefers the
rock-salt site (Sec.~\ref{sec:planes}), so the assumption has to be tested, and calculations for bulk crystals had
already found that chemical and external pressure act differently \cite{geisler2024,zhang2023}. The lattice constants
are nevertheless the structural quantities known for nearly every sample, films included, and so they are the common
axis on which pressure, strain and substitution are compared. This paper asks what that axis leaves undetermined.

The superconducting quantity compared across samples is equally coarse. An \emph{onset} is the temperature at which
the resistance begins to fall below its normal-state trend; sources define it differently, zero resistance is reached
at a lower temperature or not at all, and a sample with no onset has only an upper bound, the lowest temperature
measured. We therefore use onsets only as two classes, with a cut at 30~K, and only in the secondary analysis
(Sec.~\ref{sec:onsets}).

\subsection{Lattice constants and the relaxed structure}\label{sec:bg_constraint}

In the Born--Oppenheimer approximation a composition $X$ has a total energy $E_X(\ap,c,\mathbf R)$, where $\mathbf R$
collects the internal coordinates that the cell allows: the heights of the atoms along $c$, the tilt and the in-plane
displacements of the oxygens. The operations of Sec.~\ref{sec:bg_routes} are different constraints on it. A crystal under hydrostatic pressure
$P$ minimises the enthalpy $E_X+PV$, with $V$ the volume of the cell, over $(\ap,c,\mathbf R)$. A film has $\ap$ fixed by its substrate and, with a free
surface, no stress along $c$, so it minimises $E_X$ over $(c,\mathbf R)$ at fixed $\ap$. Substitution changes $X$. The calculations of this paper
impose both lattice constants at measured values and minimise over the internal coordinates alone,
\begin{equation}
\mathbf R^*_X(\ap,c)=\operatorname*{arg\,min}_{\mathbf R}\,E_X(\ap,c,\mathbf R),
\label{eq:relax}
\end{equation}
which defines a relaxed bilayer for each composition at each lattice. A bond length or a layer thickness $d$ is a
function of $\mathbf R$, and the matched-lattice contrast is
\begin{equation}
\Delta d(\ap,c)=d\big[\mathbf R^*_{\rm Y}(\ap,c)\big]-d\big[\mathbf R^*_{\rm La}(\ap,c)\big],
\label{eq:contrast}
\end{equation}
with Y for La$_2$YNi$_2$O$_7$ and La for \LNO.
The lattice constants are two numbers and $\mathbf R$ has many components, so nothing requires $\Delta d$ to vanish;
comparing samples through their lattice constants assumes that it is small. Equation~(\ref{eq:contrast}) makes the
composition the only difference, which a comparison of each compound on its own lattice cannot do.

Two further quantities qualify the comparison. The stress along $c$, $\sigma_{zz}=(c/V)\,\partial E_X/\partial c$ at
$\mathbf R^*_X$, measures how far the imposed $c$ is from the one that composition $X$ would choose at that $\ap$. It
is not zero where a measured $c$ is not the relaxed one (Sec.~\ref{sec:caxis}), and so $\Delta d$ is also followed as a
function of $c$ through the minimum of $E_X$ (Fig.~\ref{fig:cscan}). And the minimum in Eq.~(\ref{eq:relax}) is found
by local relaxation from a starting structure and a starting spin state, so other local minima, with or without tilt
and with magnetic order, are tested by relaxing from other starts (Sec.~\ref{sec:robust}).

How well $E_X$ is known limits all of this. The semilocal exchange-correlation functionals used here, that of Perdew, Burke and Ernzerhof (PBE) \cite{pbe1996} and its revision for solids (PBEsol) \cite{pbesol2008}, give lattice constants of solids to about a per cent, PBE on the long side, an error that PBEsol was built to reduce; an error of a per
cent in a bond of 2~\AA\ is 0.02~\AA, the size of the effect studied. The contrast of Eq.~(\ref{eq:contrast}) is a
difference between two compositions computed in the same way at the same lattice, in which a systematic error of the
functional is expected to cancel in part and cannot be assumed to cancel in full. Section~\ref{sec:robust} therefore
repeats the comparison with PBEsol, with other potentials and on denser meshes, and the predictions of
Sec.~\ref{sec:tests} are stated as differences between a film and a reference.

\paragraph{Summary of notation.} $\ap$: in-plane pseudocubic lattice constant; $c$: the conventional axis, two bilayers and two
blocks. Inner (outer) bond: from a Ni to its inner (outer) apical oxygen; a cell mean averages the Ni of a cell.
Ni--Ni or plane spacing: the distance along $c$ between the two Ni of a bilayer. $t_{\rm B}$, $t_{\rm RS}$: the
thicknesses of the bilayer and of the rock-salt block, Eq.~(\ref{eq:layers}). $\Delta$: the matched-lattice contrast,
Eq.~(\ref{eq:contrast}), film minus \LNO\ at the same $(\ap,c)$. Mixed and layered: the two arrangements of La and
$Ln$ on the rock-salt sites (Sec.~\ref{sec:cells}). Split: the difference between the two inner bonds of one Ni--O--Ni column, that is, of one bilayer; it is 0.088~\AA\
in the layered cell and zero in the mixed cell. The mixed cell has instead a difference between the inner bonds of its
two inequivalent columns, which we call the between-column difference and never the split. $n_x$, $n_z$: effective fillings of
$\dx$ and $\dz$ per Ni (Sec.~\ref{sec:wannier}). $r$: a calculated interlayer exchange relative to that of the RIXS
reference film (Sec.~\ref{sec:mexchange}). Onset: the onset temperature of superconductivity as each source reports it;
\no: no onset observed down to the lowest temperature measured. $Ln$: Pr, Nd, Sm, Eu, Dy or Y. $\Tc$: superconducting
transition temperature. $t_\perp$, $J_\perp$: interlayer hopping and exchange of the $\dz$ electrons,
Eqs.~(\ref{eq:model}) and (\ref{eq:jperp}). $\Delta_{pd}$: charge-transfer energy (Sec.~\ref{sec:bg_bond}). $x$: Sr content
of La$_{3-x}$Sr$_x$Ni$_2$O$_7$. Production and converged meshes: the two sets of $k$ points and tolerances of
Sec.~\ref{sec:dft}.

\section{Methods}\label{sec:method}

\subsection{Density-functional calculations}\label{sec:dft}

We solve the Kohn--Sham equations \cite{kohnsham1965} in a plane-wave basis with Quantum ESPRESSO \cite{qe}, with the
PBE generalised-gradient functional \cite{pbe1996} and, as a check, with PBEsol \cite{pbesol2008}, a revision of PBE
for the equilibrium structure of solids. The pseudopotentials are those of the SSSP efficiency library (Standard Solid-State Pseudopotentials, version 1.1.2) \cite{sssp} for La, Ni, O, Sr and Y and projector-augmented-wave (PAW) potentials of pslibrary 1.0.0 with the $4f$ electrons in the core for Pr, Nd, Sm, Eu and Dy \cite{pslibrary}, with plane-wave cutoffs of 40 and 320~Ry for the wavefunctions and the charge density (written 40/320~Ry below; 1~Ry = 13.6~eV); file names and checksums
are in the archive (Data availability). Brillouin-zone sums use Monkhorst--Pack meshes of $k$ points \cite{mp1976}, written $n_1\times n_2\times n_3$ for the numbers of points along the three reciprocal axes, with
Marzari--Vanderbilt smearing of 0.02~Ry \cite{mv1999}, since all cells are metallic. Forces and stresses follow from
the Hellmann--Feynman theorem and its extension to strain \cite{nielsen1985}. Lattice constants are imposed at measured
values and the internal coordinates relaxed with the Broyden--Fletcher--Goldfarb--Shanno (BFGS) algorithm, without spin polarization: in the 24-atom cells to residual forces below $10^{-3}$~Ry/bohr (1~Ry/bohr = 25.7~eV/\AA) and energy changes below $10^{-5}$~Ry on a $4\times4\times2$ mesh, in the 12-atom cells to
$2\times10^{-3}$~Ry/bohr and $10^{-4}$~Ry on a $6\times6\times6$ mesh. We call these the production meshes and settings. The cells of Table~\ref{tab:struct}, Fig.~\ref{fig:one}b and the PBE part of Table~\ref{tab:robust} were relaxed again on the converged meshes, $6\times6\times3$ and $9\times9\times9$, with forces below $10^{-4}$~Ry/bohr. Section~\ref{sec:robust} gives the change of the structural contrast with $k$ mesh and tighter settings, with
spin polarization and with one consistent family of potentials. For the DFT$+U$ estimate of the exchange (Sec.~\ref{sec:mexchange}; $+U$ for short) an on-site Hubbard repulsion $U$ is added on Ni $3d$ in the simplified rotationally invariant form
\cite{dudarev1998}, with orthogonalised atomic projectors.

\subsection{Cells and arrangements}\label{sec:cells}

Films are 24-atom cells (two formula units) with an $a^-a^-c^0$ tilt at $\ap=3.75$~\AA\ and the measured $c$
\cite{osada2026}, two of the six $A$ sites occupied by $Ln$. Such a cell contains two columns of Ni along $c$, which
form the two sublattices of a checkerboard in each plane. Both $Ln$ ions sit on rock-salt sites, in one of two ordered
arrangements. In the \emph{mixed} arrangement La and $Ln$ are mixed in each rock-salt layer, and the two columns become
inequivalent: one has $Ln$ beyond its outer oxygens and the other La. In the \emph{layered} arrangement both $Ln$ sit
in one rock-salt layer of each bilayer, and the two Ni of a bilayer become inequivalent, one next to the $Ln$ layer
and one next to the La layer. \LNO\ is computed at the lattice constants of each film; at the lattices of the films
with small ions its tilt relaxes away, and its numbers come from 12-atom cells. For the Eu and Dy films the
mixed-arrangement bonds and tilt energies are computed with Sm and Y in their place at the measured $c$ of those films;
these proxies are marked wherever they appear. 12-atom untilted cells are used for Wannier models \cite{wannier90} of
the Ni $d$ and O $p$ states; for the La and Y films such models were also built in the 24-atom cell, with the tilt and
with the tilt removed. Sr doping, La$_{3-x}$Sr$_x$Ni$_2$O$_7$ with $x$ the Sr content per formula unit, is treated as a compensated charge. Explicit Sr on one rock-salt site, in untilted cells at $x=0.25$ and 0.5, lowers the $+U$ part of the exchange by $0.27\,x$ and the cluster part by $0.10\,x$ relative to the charge (the two parts are the estimates of Sec.~\ref{sec:mexchange}); Supplemental Sec.~\ref{S-s:tilt} gives the counts with that correction.

Two La cells recur and we name them apart. The \emph{Osada La film} is the La film of the series of
Ref.~\cite{osada2026}, $c=20.87$~\AA, with no onset observed. The \emph{RIXS reference film} is a \LNO\ film on \SLAO\
at $c=20.78$~\AA, the cell to which the measured exchange ratios of Ref.~\cite{zhong2025} are referred; every exchange
is given relative to it.

\subsection{Structural observables}\label{sec:observables}

Bond lengths are read from the relaxed cells by two scripts, \texttt{analysis/\allowbreak structure\_table\_k.py} for
Table~\ref{tab:struct} and Fig.~\ref{fig:one}b and \texttt{structure\_\allowbreak table.py} for the rest. A value for \LNO\ at a
film lattice is either a cell computed at that $c$ (``direct'') or interpolated in $c$ between computed cells; nothing
is extrapolated. Cell means are averages over the Ni of a cell; a value for one Ni or one column is labelled as such.
Layer thicknesses are the projections of Eq.~(\ref{eq:layers}) (\texttt{analysis/layers.py}): for each Ni, the
projections of its bonds to the inner and to the outer apical oxygen; the bilayer, from outer oxygen to outer oxygen,
is twice their sum averaged over the Ni of the cell, and the rock-salt block is the rest of $c/2$.

\subsection{Magnetic order}\label{sec:mmag}

The relaxations of the main comparison are non-magnetic. Whether magnetic order moves the bonds is tested in the
24-atom cells of \LNO\ and of the Y film at the Y lattice, relaxed again in collinear spin-polarized PBE from three
ordered starts: ferromagnetic; A-type, with each NiO$_2$ plane ferromagnetic and the two planes of a bilayer
antiparallel; and G-type, antiparallel between neighbours in the plane as well as across the bilayer, which the
checkerboard of the two columns allows. Each start carries a spin polarization of $\pm0.5$ on Ni (the fraction of the
atomic valence charge polarized in the starting density), the antiferromagnetic starts begin from the non-magnetic
relaxation of the same cell, and all relax on the production mesh to forces below $10^{-4}$~Ry/bohr. Moments, in Bohr magnetons $\mu_B$, are integrated in atomic spheres.
Each ordered film is compared with \LNO\ relaxed from the same start, and its energy with the non-magnetic relaxation of
the same arrangement.

\subsection{Wannier models and fillings}\label{sec:wannier}

Maximally localised Wannier functions \cite{mlwf2012,wannier90} of the Ni $d$ and O $p$ states give a tight-binding
Hamiltonian for each untilted cell, from which the hoppings and levels of the cluster of Sec.~\ref{sec:mexchange} are
read without change. Orbital fillings $n_x$ and $n_z$ come from these models by dividing the holes above the
chemical potential between the two $e_g$ orbitals in proportion to their $d$ weight, so that $n_x+n_z=1.5-q/2$ per Ni
with $q$ holes per formula unit; a grid of $48^3$ $k$ points converges $n_x$ to 0.002. Holes on oxygen are thereby counted with the
orbital they hybridise with: $n_x$ and $n_z$ are effective fillings, not occupations of atomic orbitals, and only
differences between cells are used. The Hall coefficient of Appendix~\ref{app:hall} is computed from the same models in
Boltzmann theory.

\subsection{Interlayer exchange}\label{sec:mexchange}

The interlayer exchange enters only the secondary analysis, and two estimates of it err in opposite directions
(Supplemental Sec.~\ref{S-s:cal}). The first is the singlet--triplet splitting $J_\perp=E_{\rm T}-E_{\rm S}$, the energy of the lowest triplet less that of the lowest singlet, of a Ni$_2$O$_{11}$ cluster with the hoppings and levels of the Wannier model: the $\dz$ orbitals of the two Ni of a bilayer
and the three $2p$ orbitals of its eleven oxygens, with two holes, on-site repulsions $U_d$ on $\dz$ and $U_p$ on
oxygen, solved exactly. It is Eq.~(\ref{eq:jperp}) with the oxygens kept and without the $\dx$ holes. The second is a
DFT$+U$ energy difference between parallel and antiparallel alignment of the two ferromagnetic planes of a bilayer,
which contains band energy besides superexchange; the magnetic force theorem \cite{liechtenstein1987} checks how much
of it is an exchange of the $\dz$ electrons. Each is taken relative to the RIXS reference film computed without tilt, which gives the ratios $r_{\rm cluster}$ and $r_{+U}$, and their mix with one weight $w$, $r=(1-w)\,r_{\rm cluster}+w\,r_{+U}$, is fixed by three measured RIXS ratios; $r$ is the calibrated exchange. Values ``with the tilt'' multiply
each part by the ratio of its tilted to its untilted cell and keep that untilted denominator, so that tilted and
untilted values share one scale; on it the reference film itself is 0.945 with its own tilt
(Supplemental Sec.~\ref{S-s:tilt}). Since a threshold is unchanged
by any monotonic rescaling, the calibration enters the tests only through $w$.

\subsection{Classification of onsets}\label{sec:mstat}

The secondary test asks whether one scalar variable, written $v$ here since $x$ is the Sr content, carries a threshold for an onset of 30~K or more across
heterogeneous samples. A threshold classifier assigns a condition to the class ``30~K or more'' when $v$ lies on one side of a cut $\theta$. Candidate cuts are the midpoints between neighbouring values of $v$ in the training data, and
the optimal cuts are those that misplace the fewest training conditions. Two rules fix $\theta$ among them. With a
series held out, $\theta$ is the mean of all optimal cuts. In the original test, where the threshold from the 22
lattice samples was applied to the films, $\theta$ is the midpoint of the lowest unbroken run of optimal cuts, a window
bounded by the two sample values that enclose it; where a second run does as well it is reported
(Supplemental Sec.~\ref{S-s:weight}). Within
one pressure series any variable monotonic in pressure is perfectly separable, so the classifier is validated by
holding out whole series: $\theta$ is placed on all series but one and the held-out series is predicted, for each
series in turn. We report the pooled number of conditions misplaced and the mean over series of the fraction
misplaced, which counts each series once, against the baseline that predicts the larger class for every condition. A
non-detection is the class ``below 30~K'' and needs no temperature. Where a fit in temperature needs one
(Supplemental Sec.~\ref{S-s:size}), a non-detection is entered as 0~K and, as a sensitivity test, as an upper bound at a
floor, which contributes only the excess of the prediction over the floor.

\section{Same lattice, different bilayer}\label{sec:struct}

\subsection{Where the contraction goes}\label{sec:control}

At a fixed in-plane lattice the half cell divides into a bilayer and a rock-salt block, Eq.~(\ref{eq:layers}), and
the two compositions divide it differently (Table~\ref{tab:struct}, Fig.~\ref{fig:one}b). The exact comparison is
between the two cells at the same imposed lattice, $\ap=3.75$~\AA\ and $c=19.85$~\AA. There the rock-salt block of the
Y film is 1.696~\AA\ thick and that of \LNO\ 1.833~\AA: the block is 0.137~\AA\ thinner in the film and, the half cell
being the same, the bilayer is 0.137~\AA\ thicker (0.141~\AA\ in the layered arrangement, whose block is 1.691~\AA). Of
the extra thickness of the bilayer, 0.042~\AA\ lies in the Ni--Ni spacing and 0.095~\AA\ in the two outer apical bonds
projected on $c$.

Two cells at one lattice do not say how either was reached, and two further accountings answer that in different
senses. The first compares both end points with a common starting structure, the Osada La film at $c=20.87$~\AA, whose
half cell is 0.510~\AA\ longer. Relative to that structure, 30\% of the shortening of the half cell lies in the
rock-salt block at the Y end point (0.153~\AA), compared with 3\% for \LNO\ at the same final lattice (0.016~\AA). In
both end points most of the shortening lies in the bilayer, 70\% and 97\%: the Ni--Ni spacing is shorter by 0.028~\AA\
in the Y film and by 0.069~\AA\ in \LNO, and the two outer apical bonds, projected on $c$, by 0.329 and 0.424~\AA\
together. The two shares are not of one kind. The path to \LNO\ changes the lattice at fixed composition; the path to
the Y film changes composition and lattice together, and its 30\% is not the share that a Y film puts into its block
when it is compressed.

The second accounting is that share, the division of a contraction of $c$ at fixed composition, and the scan of
Sec.~\ref{sec:caxis} gives it (production mesh; \texttt{analysis/layers\_scan.py}). Between $c=20.85$ and 19.85~\AA\
\LNO\ puts 92\% of the shortening into its bilayer and 8\% into its block, and the Y film 98 to 99\% and 1 to 2\%; the
untilted reference cells of bulk \LNO\ at the lattices measured at 0 and 18~GPa put 87\% into the bilayer.\BulkTiltNote{}
A compression therefore goes into the bilayer in either
composition. What Y changes is the block itself, which at every $c$ of the scan is 0.13 to 0.16~\AA\ thinner than in
\LNO, with the bilayer thicker by the same amount.\LaTiltLayers{} This is the picture of Eq.~(\ref{eq:springs}) with a
stiff block and a softer bilayer: an imposed contraction goes to the bilayer whatever the composition, and Y lowers the
natural thickness of the block. The picture ends there: it does not say which bond of the bilayer is longer for it.

The bond lengths say which. \LNO\ at the lattice of the Y film shortens its mean inner apical bond, the
bond that carries the coupling between the two planes, to 1.932~\AA, from 1.972~\AA\ in the Osada La film (1.967~\AA\
for \LNO\ itself at $c=20.78$~\AA); the untilted bulk reference cells do the same, from 1.973~\AA\ at the lattice of ambient pressure to
1.934~\AA\ at that of 18~GPa. In the Y film the mean inner bond stays at 1.964~\AA\ (1.965~\AA\ layered). What contraction
the bilayer of the film does take falls on one outer apical bond (Fig.~\ref{fig:two}c). The bond whose oxygen has La,
not the small ion, beyond it along $c$ shortens from 2.33~\AA\ in the Osada La film to 2.066~\AA\ in the mixed Y film,
below the 2.114~\AA\ of \LNO\ at that lattice; the bond whose oxygen has the small ion beyond it stays at 2.302~\AA\
(2.28 to 2.38~\AA\ across the series). Strain acts in the same way, on the outer bond and not on the inner one
\cite{wang2026jt}.

\subsection{Along the series}\label{sec:series}

The same holds for every lanthanide, and the contrast grows as the ion gets smaller (Fig.~\ref{fig:two},
Table~\ref{tab:series}, production mesh). The mean inner bond averages 1.96 to 1.98~\AA\ in all seven films. In \LNO\
held at the same lattices (untilted 12-atom cells) it falls with $c$: on the converged mesh of Table~\ref{tab:struct},
from 1.967~\AA\ at $c=20.78$~\AA, the lattice of the RIXS reference film, to 1.932~\AA\ at the $c$ of the Y film
(1.926~\AA\ on the production mesh of Table~\ref{tab:series}); the tilted 24-atom cells of the RIXS reference film and
of the Osada La film give 1.970 and 1.972~\AA. The difference between a film and \LNO\ at its lattice is $+0.014$ and
$+0.018$~\AA\ in the mean inner bond for Pr and Nd, $+0.025$ to $+0.027$~\AA\ for Sm and Eu, and $+0.036$~\AA\ for Dy
and Y, with $+0.013$ to $+0.051$~\AA\ in the plane spacing; in the Pr, Nd and Sm films the spacing is even 0.01 to
0.02~\AA\ larger than in the La film. At the lattice of the Y film the converged mesh gives $+0.032$~\AA\ in the inner
bond and $+0.042$~\AA\ in the spacing (mixed arrangement; $+0.033$ and $+0.041$~\AA\ layered; Table~\ref{tab:robust}).

\subsection{Two observables, two questions}\label{sec:two}

The mean of the two inner bonds of a bilayer and the two bonds taken singly answer different questions, and a
measurement should be designed for one of them (Fig.~\ref{fig:one}b). Section~\ref{sec:bg_bond} gave the reason: the
interlayer coupling depends on the two bonds through their mean at first order, while their difference makes the two Ni
of a bilayer inequivalent. The \emph{mean} tests compression: it is 1.964 to
1.965~\AA\ in the Y film in either arrangement and 1.932~\AA\ in \LNO\ at the same lattice, and the arrangement changes
it by 0.001~\AA. The \emph{split} tests the arrangement. In the mixed cell the two inner bonds of one column are equal,
and those of its two inequivalent columns differ by 0.013~\AA. If the small ions collect in one rock-salt layer of each
bilayer (Sec.~\ref{sec:planes}), the inner oxygen moves off the centre of the bilayer, towards the Ni next to the $Ln$
layer, and the two inner bonds within one column differ by 0.088~\AA.

\begin{figure*}[t]
\centering
\includegraphics[width=\linewidth]{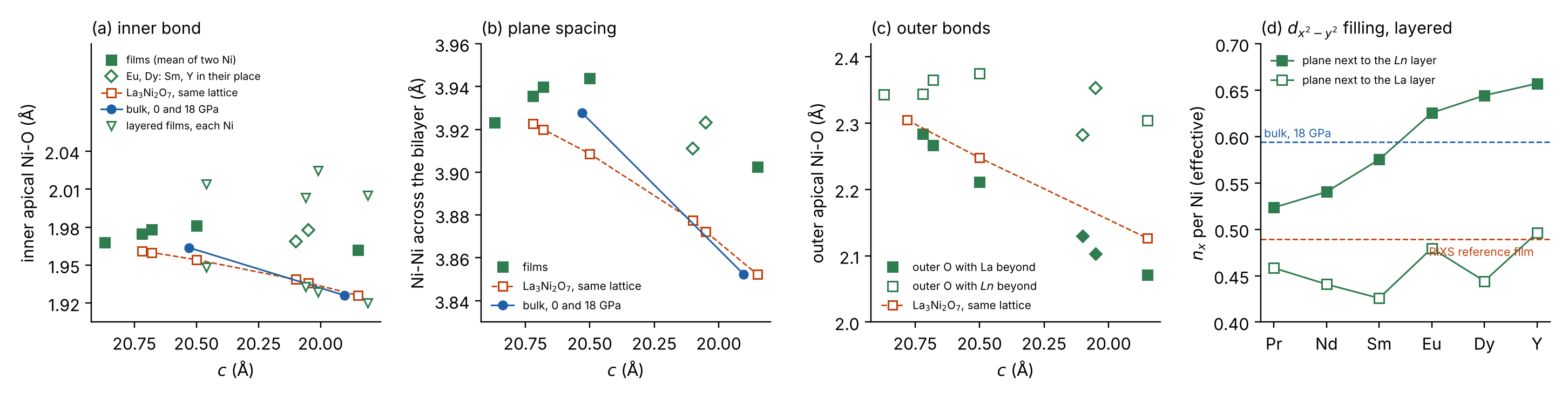}
\caption{The contraction along the series. (a) Mean inner apical Ni--O bond against $c$: films in the mixed
arrangement (filled squares; the Osada La film at $c=20.87$~\AA), the Eu and Dy films computed with Sm
and Y in their place (open diamonds), \LNO\ held at the lattice of each film (open squares, only where
computed or interpolated), bulk \LNO\ at 0 and 18~GPa, and the two Ni of the layered Sm, Eu, Dy and Y
films with the real ions (triangles). (b) Ni--Ni spacing across the bilayer. (c) Outer apical bonds of
the films, for the oxygen with La (filled) or with $Ln$ (open) beyond it along $c$, and of \LNO\ at the
same lattice. (d) Effective $\dx$ filling of the two planes of a bilayer in the layered arrangement, a
calculated preference that has not been observed, with the RIXS reference film and bulk at 18~GPa.
Production meshes, as in Table~\ref{tab:series}; converged values in Table~\ref{tab:struct}.}
\label{fig:two}
\end{figure*}

The off-centre inner oxygen appears in all four films computed in the layered arrangement with the real ions, Sm, Eu,
Dy and Y (Fig.~\ref{fig:two}a; production mesh). The inner bond on the $Ln$ side is 1.948, 1.933, 1.929 and
1.920~\AA, shorter than in \LNO\ at the same lattice by 0.006~\AA\ (Sm, Eu, Y; 0.011~\AA\ for Y at converged $k$) and
0.0075~\AA\ (Dy); on the other side it is 2.014, 2.003, 2.024 and 2.005~\AA. The two inner bonds thus differ by 0.066,
0.071, 0.096 and 0.085~\AA, a split that does not follow the ionic radius (Dy above Y). The outer bond is 2.15, 2.08,
2.05 and 2.04~\AA\ on the $Ln$ side and 2.45, 2.36, 2.43 and 2.34~\AA\ on the La side. The plane next to the $Ln$
layer then has both apical bonds short (in the Y film at converged $k$, 1.921 and 2.034~\AA; Fig.~\ref{fig:one}b) and
the other both long (2.009 and 2.335~\AA). Pressure compresses both planes of a bilayer alike; in a layered film the
small ion compresses one plane slightly more than \LNO\ at the same lattice and stretches the other. Both observables
presuppose that the composition and stacking of the film are known, which is the subject of the next subsection;
Sec.~\ref{sec:tests} gives the precision each needs.

\begin{table}[t]
\centering
\caption{Bonds and layers behind Fig.~\ref{fig:one}b (\AA), all at $\ap=3.75$~\AA\ except bulk. Cell: 24t, tilted
24-atom; 12u, untilted 12-atom. Cell means average the Ni of the cell, and the indented rows are single
columns or single Ni. Outer: the two outer apical bonds where they differ (La beyond / Y beyond for the
mixed cell, by the Y layer / by the La layer for the layered cell). Rock-salt: the block between the outer apical
oxygen planes of neighbouring bilayers, along $c$ (Sec.~\ref{sec:method}). The Osada La film is the reference
of the colours in Fig.~\ref{fig:one}b; the RIXS reference film is the reference of the exchange
(Supplemental Sec.~\ref{S-s:cal}); the 12u cell at $c=20.78$~\AA\ is the \LNO\ value quoted in
Sec.~\ref{sec:control}. The two bulk rows are untilted reference cells at the lattices measured at 0 and 18~GPa; bulk
at ambient pressure is tilted (Sec.~\ref{sec:bg_struct}), so its row is a reference and not the ambient structure;
relaxing the tilt at that lattice changes the inner bond by $+0.003$~\AA\ and the block by $-0.013$~\AA\
(Sec.~\ref{sec:control}).
Converged meshes (Sec.~\ref{sec:robust}).}
\label{tab:struct}
\footnotesize
\setlength{\tabcolsep}{2.5pt}
\resizebox{\columnwidth}{!}{\begin{tabular}{llccccc}
\toprule
structure & cell & $c$ (\AA) & inner & outer & Ni--Ni & rock-salt\\
\midrule
Osada La film & 24t & 20.87 & 1.972 & 2.332 & 3.933 & 1.849\\
RIXS reference film & 24t & 20.78 & 1.970 & 2.309 & 3.931 & 1.850\\
\LNO\ at the RIXS-reference lattice & 12u & 20.78 & 1.967 & 2.296 & 3.934 & 1.864\\
\LNO\ at the Y-film lattice & 12u & 19.85 & 1.932 & 2.114 & 3.864 & 1.833\\
bulk \LNO, 0~GPa & 12u & 20.53 & 1.973 & 2.224 & 3.945 & 1.872\\
bulk \LNO, 18~GPa & 12u & 19.90 & 1.934 & 2.127 & 3.867 & 1.831\\
Y film, mixed, mean & 24t & 19.85 & 1.964 & 2.066 / 2.302 & 3.906 & 1.696\\
\quad column, Y beyond & 24t & 19.85 & 1.957 & 2.302 & -- & --\\
\quad column, La beyond & 24t & 19.85 & 1.970 & 2.066 & -- & --\\
Y film, layered, mean & 24t & 19.85 & 1.965 & 2.034 / 2.335 & 3.905 & 1.691\\
\quad Ni by the Y layer & 24t & 19.85 & 1.921 & 2.034 & -- & --\\
\quad Ni by the La layer & 24t & 19.85 & 2.009 & 2.335 & -- & --\\
\bottomrule
\end{tabular}}
\end{table}

\begin{table}[t]
\centering
\caption{Mean inner apical bond and Ni--Ni spacing (\AA) of each film (mixed arrangement, tilted cell)
and of \LNO\ held at the same lattice, with their difference $\Delta$. $^{*}$Computed with Sm (Eu) or
Y (Dy) at the measured $c$ of the film. $^{i}$Interpolated in $c$ between computed \LNO\ cells.}
\label{tab:series}
\footnotesize
\setlength{\tabcolsep}{3pt}
\resizebox{\columnwidth}{!}{\begin{tabular}{lccccccc}
\toprule
 & & \multicolumn{3}{c}{mean inner bond} & \multicolumn{3}{c}{Ni--Ni}\\
film & $c$ & film & \LNO & $\Delta$ & film & \LNO & $\Delta$\\
\midrule
Pr & 20.72 & 1.975 & 1.961$^{i}$ & $+0.014$ & 3.935 & 3.923 & $+0.013$\\
Nd & 20.68 & 1.978 & 1.960$^{i}$ & $+0.018$ & 3.940 & 3.920 & $+0.020$\\
Sm & 20.50 & 1.981 & 1.954$^{i}$ & $+0.027$ & 3.944 & 3.909 & $+0.035$\\
Eu$^{*}$ & 20.10 & 1.964 & 1.939 & $+0.025$ & 3.911 & 3.877 & $+0.034$\\
Dy$^{*}$ & 20.05 & 1.972 & 1.936$^{i}$ & $+0.036$ & 3.923 & 3.872 & $+0.051$\\
Y & 19.85 & 1.962 & 1.926 & $+0.036$ & 3.902 & 3.852 & $+0.050$\\
\bottomrule
\end{tabular}}
\end{table}

\subsection{Is the imposed lattice the lattice of the Y bilayer?}\label{sec:caxis}

Everything above imposes the measured $c$ on a stoichiometric cell, and for three films that is the
least secure input of the paper. A film chooses its own $c$ at the $\ap$ of its substrate
(Sec.~\ref{sec:bg_constraint}), so a measured $c$ that the stoichiometric cell holds only under stress needs an
explanation. Against the ionic radius, the measured $c$ of the La, Pr, Nd and Sm
films lies on a straight line to 0.03~\AA. The Eu, Dy and Y films lie 0.37, 0.26 and 0.42~\AA\ below
it, and the relaxed cells follow the line and not the films: holding the model at the measured $c$
corresponds to a stress of 2.4 to 4.6~GPa along $c$, which a film with a free surface does not carry.
These are the three substituted films below the 30~K cut. The short $c$ can be read in four ways, and they bear on the
comparison differently.

\emph{If the film is stoichiometric and its $c$ is as measured,} it is the calculation above.

\emph{If the film is stoichiometric but its bilayer is not at the reported $c$,} the contrast survives. \CscanText{}

\LaTiltText{}

\emph{If the film is lanthanide-rich,} with the excess on the rock-salt sites, the measured $c$ needs La:$Ln$ near
1.2:1.8 for Eu and Y and 1.5:1.5 for Dy, and the contrast grows: LaY$_2$Ni$_2$O$_7$ at the Y lattice has a mean inner
bond of 2.016~\AA, 0.084~\AA\ above \LNO\ (Table~\ref{tab:robust}). Only with the excess Y between the two NiO$_2$
planes does the plane spacing fall below that of \LNO, by 0.082~\AA, and even there the inner bond is 0.010~\AA\
longer; that site costs 567~meV per formula unit more than the rock-salt site, and Sm is observed in the rock-salt
block \cite{osada2026}. Within the compositions we computed, a small ion on the rock-salt site does not shorten the
mean inner bond as pressure does.

\emph{If the film is intergrown,} with other stacking sequences in the Eu, Dy and Y films, as are known in bulk
crystals (Sec.~\ref{sec:bg_struct}), the $c$ read from the 006 reflection (00$\ell$ with $\ell=6$) alone \cite{osada2026} is not the $c$ of their bilayer blocks. That does not change the comparison between
the two compounds at the imposed lattice, which is a statement about \LNO\ and La$_2$YNi$_2$O$_7$, but it would mean
that the real Y film is not at that lattice. No cell here tests it; several 00$\ell$ reflections with local imaging
would (Sec.~\ref{sec:tests}).

\CscanFigure{}

\subsection{Numerical, magnetic and functional checks}\label{sec:robust}

The contrast at the Y lattice is a difference of a few hundredths of an \aa ngstr\"om, so we list every
variant we have computed there (Table~\ref{tab:robust}). In PBE at converged $k$, in both arrangements
of La and Y and with or without the tilt, the mean inner bond of the film exceeds that of \LNO\ at the
same lattice by 0.029 to 0.033~\AA\ and the plane spacing by 0.041 to 0.059~\AA. The tilt shortens the
plane spacing of the film by 0.017 to 0.018~\AA\ and lengthens the mean inner bond by 0.003 to
0.004~\AA; the arrangement changes either by 0.001~\AA. The variants differ by much less than the contrast.

\ConvText{}

Magnetic order could move bonds on this scale, so it is a check of its own (the starts are those of
Sec.~\ref{sec:mmag}). A ferromagnetic start leaves \LNO\ non-magnetic, gives the Y film 0.36~$\mu_B$ per Ni on the column whose outer oxygens face La, and
raises the contrast by 0.003~\AA\ (inner) and 0.005~\AA\ (Ni--Ni). \AFMText{} The ferromagnetic, A-type and G-type states are the
simplest collinear orders that the 24-atom cell holds; the spin-density wave of bulk \LNO\ (Sec.~\ref{sec:bg_model}) has a longer period and is
not among them.

\begin{table*}[t]
\centering
\caption{Robustness of the contrast at the lattice of the Y film ($\ap=3.75$, $c=19.85$~\AA): mean
inner apical bond, Ni--Ni spacing (\AA) and their difference $\Delta$ from \LNO\ held at the same
lattice. Tilted variants are 24-atom cells; energies per formula unit (f.u.). Upper part PBE on
converged meshes, with both differences (inner / Ni--Ni) on the production meshes in the column
``$\Delta$, $4\times4\times2$''; middle part a functional sensitivity check, PBEsol with the PBE
pseudopotentials on the production meshes, each against its own \LNO\ reference; lower part the magnetic checks, PBE
on the production mesh in 24-atom cells, each against the 24-atom \LNO\ cell relaxed from the same start, with the energy against the
non-magnetic cell of the same arrangement and the moments in the atomic spheres of the Ni whose outer oxygen has La or
Y beyond it. Script: \texttt{analysis/robust\_table.py}.}
\label{tab:robust}
\footnotesize
\setlength{\tabcolsep}{4pt}
\resizebox{\textwidth}{!}{\begin{tabular}{llcccccl}
\toprule
variant & composition & inner & $\Delta$ & Ni--Ni & $\Delta$ & $\Delta$, $4\times4\times2$ & note\\
\midrule
\LNO, same lattice & \LNO & 1.932 & -- & 3.864 & -- & -- & 12-atom cell; does not tilt\\
mixed, tilted & La$_2$YNi$_2$O$_7$ & 1.964 & $+0.032$ & 3.906 & $+0.042$ & $+0.036$ / $+0.050$ & arrangement of Figs.~\ref{fig:one} and \ref{fig:two}\\
layered, tilted & La$_2$YNi$_2$O$_7$ & 1.965 & $+0.033$ & 3.905 & $+0.041$ & $+0.037$ / $+0.048$ & 59~meV/f.u.\ below mixed\\
mixed, untilted & La$_2$YNi$_2$O$_7$ & 1.961 & $+0.029$ & 3.922 & $+0.058$ & $+0.031$ / $+0.061$ & tilt gains 148~meV/f.u.\\
layered, untilted & La$_2$YNi$_2$O$_7$ & 1.961 & $+0.029$ & 3.923 & $+0.059$ & $+0.030$ / $+0.060$ & 75~meV/f.u.\ below mixed\\
Y-rich, rock-salt, tilted & LaY$_2$Ni$_2$O$_7$ & 2.016 & $+0.084$ & 4.000 & $+0.136$ & $+0.090$ / $+0.148$ & La:Y = 1:2; the measured $c$ needs about 1.2:1.8\\
Y-rich, extra Y between planes, tilted & LaY$_2$Ni$_2$O$_7$ & 1.942 & $+0.010$ & 3.782 & $-0.082$ & $+0.018$ / $-0.064$ & 567~meV/f.u.\ above the rock-salt site\\
\midrule
\LNO, same lattice, PBEsol & \LNO & 1.922 & -- & 3.843 & -- & -- & 12-atom; from a tilted seed it relaxes back (Ni--O--Ni 178.1$^\circ$, inner 1.923)\\
mixed, tilted, PBEsol & La$_2$YNi$_2$O$_7$ & 1.955 & $+0.034$ & 3.890 & $+0.047$ & -- & PBEsol functional, PBE pseudopotentials\\
layered, tilted, PBEsol & La$_2$YNi$_2$O$_7$ & 1.955 & $+0.034$ & 3.886 & $+0.043$ & -- & 52~meV/f.u.\ below mixed\\
\midrule
\LNO, same lattice, 24-atom & \LNO & 1.928 & -- & 3.855 & -- & -- & 24-atom; the ferromagnetic and A-type starts return to it\\
\LNO, 24-atom, G-type start & \LNO & 1.929 & -- & 3.858 & -- & -- & within 1~meV/f.u.\ of non-magnetic; 0.19~$\mu_B$; reference of the G-type rows\\
mixed, tilted, non-magnetic & La$_2$YNi$_2$O$_7$ & 1.962 & $+0.034$ & 3.902 & $+0.047$ & -- & reference of the magnetic rows below\\
mixed, tilted, ferromagnetic start & La$_2$YNi$_2$O$_7$ & 1.965 & $+0.038$ & 3.907 & $+0.052$ & -- & $-4.3$~meV/f.u.; 0.36 / 0.03~$\mu_B$ (La / Y beyond)\\
mixed, tilted, A-type start & La$_2$YNi$_2$O$_7$ & 1.966 & $+0.038$ & 3.909 & $+0.053$ & -- & $-4.3$~meV/f.u.; 0.15 / 0.39~$\mu_B$ (La / Y beyond)\\
mixed, tilted, G-type start & La$_2$YNi$_2$O$_7$ & 1.970 & $+0.041$ & 3.913 & $+0.055$ & -- & $-19.3$~meV/f.u.; 0.63 / 0.30~$\mu_B$ (La / Y beyond)\\
layered, tilted, non-magnetic & La$_2$YNi$_2$O$_7$ & 1.963 & $+0.035$ & 3.900 & $+0.045$ & -- & reference of the magnetic rows below\\
layered, tilted, A-type start & La$_2$YNi$_2$O$_7$ & 1.968 & $+0.041$ & 3.909 & $+0.053$ & -- & $-16.4$~meV/f.u.; 0.30 / 0.41~$\mu_B$ (La / Y beyond)\\
layered, tilted, G-type start & La$_2$YNi$_2$O$_7$ & 1.973 & $+0.044$ & 3.917 & $+0.059$ & -- & $-18.0$~meV/f.u.; 0.32 / 0.51~$\mu_B$ (La / Y beyond)\\
\bottomrule
\end{tabular}}
\end{table*}

The functional is a check of a different kind. PBE overestimates $c$ of the relaxed Sm film by
0.28~\AA, so each cell is held at a measured $c$ shorter than its own, and a functional that binds more
tightly could change how the two compounds share the imposed contraction. As a functional sensitivity
check we relaxed \LNO\ and the Y film in both arrangements again with the PBEsol functional, keeping the
PBE pseudopotentials, at the same imposed lattice and with the same relaxation settings (Table~\ref{tab:robust}, lower
part). PBEsol shortens the apical bonds by 0.004 to 0.010~\AA\ and the plane spacings by 0.009 to
0.018~\AA, and the contrast by 0.002 to 0.005~\AA: the mean inner bond of the film exceeds that of
\LNO\ by 0.034~\AA\ in both arrangements and the plane spacing by 0.043 to 0.047~\AA, against 0.036 to
0.037 and 0.048 to 0.050~\AA\ in PBE on the same mesh. The layered arrangement stays lower than the mixed one, by
52~meV per formula unit.

The potentials are the last check. The production cells mix families (SSSP for La, Y, Sr, Ni and O, pslibrary for the
lanthanides), and the PBEsol check uses PBE potentials.\PseudoText{}

\subsection{Tilt and pressure}

The tilt grows along the series but does not order the films. The energy gained by tilting is 18~meV per formula unit
for the Osada La film, 36, 59 and 98~meV for Pr, Nd and Sm and about 150~meV for Dy and Y, where \LNO\ at the same
lattices does not tilt. The Sm film is tilted more strongly than bulk at ambient pressure, in which no onset is
observed (98 against 39~meV), and has an onset of 41~K; at the lattice of 16~GPa, where its onset is 67~K
\cite{osada2026}, it still gains 47~meV. Under pressure the same film does what bulk does: from ambient pressure to
16~GPa its inner apical bond shortens from 1.981 to 1.963~\AA. Pressure and a small ion are different operations on
the bilayer, although both shorten $c$.

\subsection{What the result establishes}

A small ion on the rock-salt site shortens $c$ by thinning the block that holds it; pressure shortens $c$ by
compressing the bilayer. At identical imposed lattice constants \LNO\ accommodates the contraction as under pressure,
through the inner and outer apical bonds of both planes, and the films with small ions through the rock-salt block and
the outer bond whose oxygen has La beyond it. The lattice constants therefore fix the sum in
Eq.~(\ref{eq:layers}) and not its division: they do not determine the relaxed bilayer,
and diffraction of $c$ alone cannot tell whether a film has reached the bilayer of a compressed crystal. Earlier
calculations along pressure or strain paths, or along the rare-earth series on each compound's own lattice, could not
show this, since none of them holds the lattice fixed while the composition changes. The result does not show that the
inner bond, or anything else that differs between the two, is why the Y film has no onset; Sec.~\ref{sec:tests} gives
the measurements that test the structural difference itself.

\section{Two inequivalent planes}\label{sec:planes}

The second observable of Sec.~\ref{sec:two} presupposes an arrangement of the small ions. Where the small ions sit decides whether the
two planes of a bilayer are alike. Of the three $A$ sites per formula unit
two lie in the rock-salt layers and one between the NiO$_2$ planes. The small ion avoids the site between the planes, at a cost of 405~meV per formula unit for Sm
and 685~meV for Y, and microscopy of the Sm film, the only film imaged, shows Sm in the rock-salt block
\cite{osada2026}. On the rock-salt sites, the arrangement with both small ions in one rock-salt layer
of each bilayer (layered) is calculated to be lower than one with one in each layer (mixed), by 46,
47, 85 and 56~meV per formula unit for Sm, Eu, Dy and Y. This is a calculated preference over one mixed
configuration in one cell size, of the order of the thermal energy at growth, so a real film is likely
neither fully ordered nor random.

If the films are layered, their two planes differ in bonds, as above, and in filling
(Fig.~\ref{fig:two}d): the two Ni of a bilayer are no longer equivalent, the first-order effect of the split
anticipated in Sec.~\ref{sec:bg_bond}. The oxygen of each short outer bond has four $Ln$ beside it and La beyond it,
and that of each long one four La beside it and $Ln$ beyond it. The plane next to the $Ln$ layer has
0.52 (Pr) to 0.66 (Y) electrons in $\dx$ per Ni, and the plane next to the La layer keeps 0.43 to 0.50,
the value of the RIXS reference film (0.49). In each of the Sm, Eu, Dy and Y films the plane whose apical bonds are
both short is the one that gains $\dx$ electrons, and the same amount with the opposite sign is lost
from $\dz$. Ordinary diffraction hardly distinguishes the arrangements: in the relaxed cells the strong
reflections 006, 0010 and 0012 (00$\ell$ with $\ell=6$, 10 and 12) differ by less than 10\% in intensity. Only 008 is
stronger in the layered films: at 3.5 to 6.4\% of 0010 in the Sm, Eu and Dy films it grows by a factor of 1.3 to
1.9, and in the Y film, where it is only 0.4\% (mixed) and 1.0\% (layered) of 0010, by 2.5. Since stacking faults also change
weak reflections, that test needs films whose stacking is checked, and a probe that resolves the two
rock-salt layers of one block would test the arrangement directly.

\section{Fillings of film and bulk}\label{sec:fill}

Besides the interlayer coupling, the structure hands a second parameter to the low-energy model, the filling of the
two $e_g$ orbitals (Sec.~\ref{sec:bg_model}), and it responds to the lattice in a different way from the bonds. The
$\dx$ filling follows the shape of the lattice, not its volume (Table~\ref{tab:fill}). The RIXS reference film on
\SLAO\ has 0.10 fewer $\dx$ electrons per Ni than bulk, 0.49 against 0.59. Over ten untilted \LNO\ cells the filling follows
$\partial n_x/\partial\ap=+0.77$ per \AA\ and $\partial n_x/\partial c=-0.13$ per \AA: a small in-plane
lattice with a long $c$ raises the $\dx$ level against $\dz$ \cite{wang2026jt} and moves electrons into
$\dz$. Pressure shrinks both lattice constants and leaves the filling where it was, 0.59 to 0.61 for
bulk between 0 and 22~GPa and 0.49 for the film to 13~GPa. Holes from Sr go mostly into $\dz$: at a Sr content $x=0.21$, $n_z$ falls by 0.077 and $n_x$ by 0.028 per Ni. A small lanthanide raises the mean $n_x$
towards the value of bulk, to 0.54 to 0.58 for Eu, Dy and Y, through the plane next to it; the tilt
removes about half of that rise (from 0.072 to 0.037 between the RIXS reference and Y films in 24-atom models).

The fillings of the films with small ions are not confirmed by experiment. The Hall coefficient
measured at 60~K falls along the lanthanide series \cite{osada2026}, and the coefficient calculated
from the same Wannier models with one relaxation time does not (Appendix~\ref{app:hall}). Reproducing
the measured fall within a model with two lifetimes requires the hole-like sheet to scatter up to about
three times more than the electron-like one, which we cannot derive.

\begin{table}[t]
\centering
\caption{Effective fillings per Ni with the ligand holes assigned (Sec.~\ref{sec:method}), each computed
directly in the cell of the sample. Films at $\ap=3.75$~\AA; lanthanide films in the layered
arrangement. The RIXS reference film is the cell with $c=20.78$~\AA, with the onset of La films of that
lattice \cite{ko2025}. $n_x$, $n_z$: electrons per Ni in $\dx$ and in $\dz$. Sr, $x$: La$_{3-x}$Sr$_x$Ni$_2$O$_7$ films. \no: no onset observed down to the lowest temperature measured.}
\label{tab:fill}
\small
\begin{tabular}{lccc}
\toprule
 & onset (K) & $n_x$ & $n_z$\\
\midrule
RIXS reference film & 42 & 0.489 & 1.011\\
Pr film & 47 & 0.491 & 1.009\\
Nd film & 42 & 0.491 & 1.009\\
Sm film & 41 & 0.500 & 1.000\\
Eu film & 10 & 0.553 & 0.947\\
Dy film & 20 & 0.544 & 0.956\\
Y film & \no & 0.577 & 0.923\\
Sr, $x=0.09$ & 45 & 0.471 & 0.984\\
Sr, $x=0.21$ & 35 & 0.461 & 0.934\\
Sr, $x=0.38$ & \no & 0.448 & 0.862\\
bulk, ambient & \no & 0.588 & 0.912\\
bulk, 18~GPa & 83 & 0.594 & 0.906\\
\bottomrule
\end{tabular}
\end{table}

\section{Onsets: a secondary test}\label{sec:onsets}

The structural result concerns two compositions at one lattice. A separate and weaker question is whether measured
onsets can be classified across samples by lattice constants, as the comparisons of the Introduction assume, or by an
interlayer exchange calculated from them. The two analyses establish different things, and neither proves the other:
the structure shows a composition effect under controlled conditions, while the classifiers below are tested on eight
heterogeneous series of samples.

\subsection{The sample set and the endpoint}\label{sec:set}

We collected every sample we found that meets three conditions: a bilayer of composition \LNO,
La$_2$PrNi$_2$O$_7$, \LLN\ or La$_{3-x}$Sr$_x$Ni$_2$O$_7$; an onset measured, or its absence
reported, below 30~GPa; and lattice constants measured, or estimable, at the conditions of that onset
(Table~\ref{tab:all}). This gives 32 conditions in eight series: 22 in which only the lattice changes
(bulk \LNO\ and La$_2$PrNi$_2$O$_7$ under pressure, and films on three substrates, some under pressure)
and ten films at $\ap=3.75$~\AA\ (the seven films of the Osada series and three Sr-doped films). The Osada La film
meets the three conditions. It was left out when the set was first assembled, on the ground that its loss of onset is
attributed to the La/Ni ratio \cite{osada2026}, but no written rule excludes it, so the 32 conditions are the primary
set and the original 31 a labelled sensitivity analysis. The 32 conditions come from 18 specimens or pressure series
(Appendix~\ref{app:all}). Along one pressure series any quantity that is monotonic in pressure gives a perfect
threshold, so the test that matters is between series, and we hold out series and not samples.

The endpoint is an onset of 30~K or more. The measured onsets below 30~K are at most 21.4~K and the lowest at or
above it is 30~K, so every cut in that gap gives the same classes; other cuts are in Supplemental
Sec.~\ref{S-s:cuts}. Where a source reports no onset we write \no\ (no onset observed down to the lowest temperature
measured) and draw it apart from 0~K in the figures. Eight of the nine non-detections are measured curves followed to about 2~K (stated in the source or
read from its published curves; Supplemental Sec.~\ref{S-s:cuts}), which is sufficient for the class ``below 30~K'' and
claims nothing about lower temperatures. The ninth is a label, and it and one onset depend on the run of their
source: bulk \LNO\ at 8.4~GPa (no onset) and at 10.6~GPa (8~K) follow one of the five resistance runs of Ref.~\cite{li2025nsr}, and two other runs of
that work have onsets of 51 to 74~K between 8.3 and 10.9~GPa. Relabelling or leaving out the two conditions does not
change the order of the variables compared below (Supplemental Table~\ref{S-tab:bulkruns}); the counts of this section
keep the labels as first assembled. The Eu and Dy films, at 10 and 20~K, are superconducting and in the class below
30~K. A rule that predicts an onset of 30~K or more for every sample misplaces the 14 conditions below 30~K, nine with
no onset observed and five with onsets of 8 to 21.4~K; this is the baseline in Fig.~\ref{fig:three}c.

\subsection{No lattice threshold transfers between series}\label{sec:lattice}

Each candidate variable is tested by holding out one of the eight series at a time (Sec.~\ref{sec:mstat}); the tables
for each held-out series are in Supplemental Sec.~\ref{S-s:loso}.

The $c$ axis misplaces 20 of the 32 conditions (a mean error rate of 62\% per series), and $c/\ap$ 14
(42\%), no better than predicting an onset of 30~K or more for every sample (14; 41\%). Fitted to all
32 at once, $c$ still misplaces 12, because under pressure a shorter $c$ goes with a higher onset and along the
lanthanide series with a lower one. The in-plane lattice is the benchmark. It transfers between the series in which
the lattice changes, misplacing one condition (the film on NdGaO$_3$ at 20~GPa), but it cannot order a series at a
fixed lattice and misplaces five of the ten films (the Eu, Dy, Y and Osada La films and Sr at $x=0.38$): 6 of 32, 14\%
per series. The best straight line in $(\ap,c)$ misplaces 11 (46\%). Without the Osada La film the counts are 22, 13,
5 and 9 of 31. No lattice variable both carries a threshold across series and orders the films at a fixed lattice.
This is consistent with the structural result but is not evidence for it.

\subsection{A calibrated interlayer exchange}\label{sec:exchange}

The background of Sec.~\ref{sec:bg_bond} makes the interlayer exchange the natural variable to try next: it runs
through the inner apical oxygen, and the structural result says that this bond differs between samples of equal lattice
constants. In the cluster with explicit oxygens the dependence has the sign of Eq.~(\ref{eq:scaling}) and is weaker.
The singlet--triplet splitting of \LNO\ rises by 15\% from the lattice of the RIXS reference film to that of the Y film,
where Eq.~(\ref{eq:scaling}) gives about 25\% for the same change of the inner bond, and with the small ion in place it
does not rise (0.99 of the reference; Supplemental Sec.~\ref{S-s:chem}).

\begin{figure*}[t]
\centering
\includegraphics[width=\linewidth]{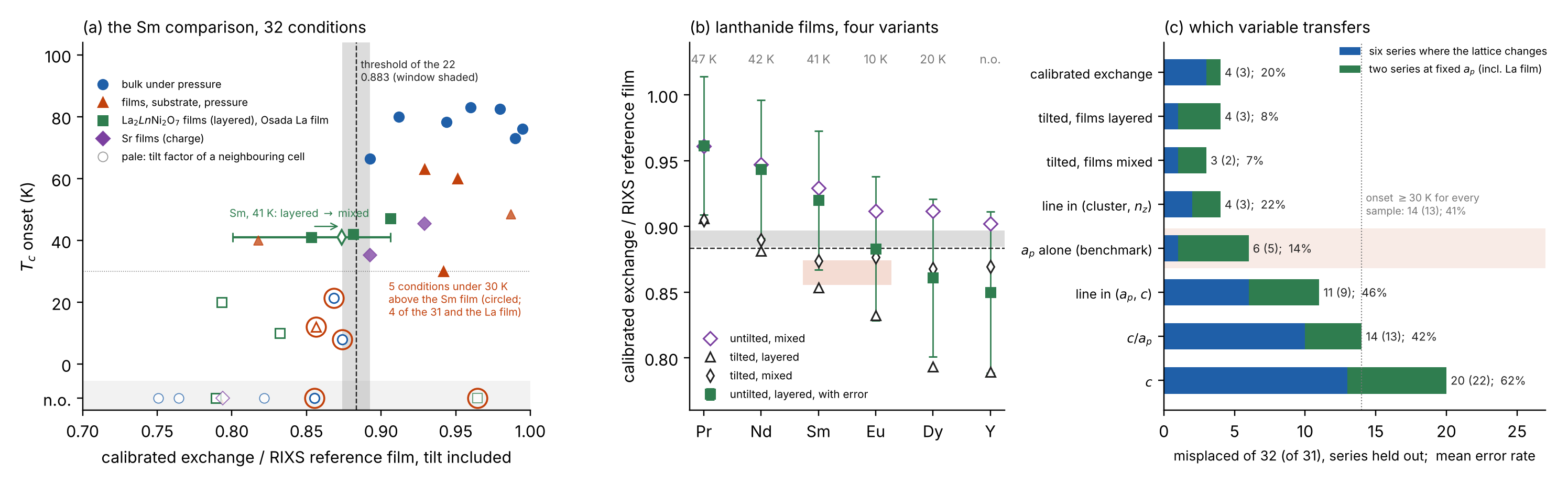}
\caption{The exchange hypothesis, the Sm comparison and the $\ap$ benchmark, 32 conditions. (a) Onset
against the calibrated interlayer exchange with the tilt correction (lanthanide films layered), relative
to the RIXS reference film. Filled: onset of 30~K or more. Open symbols in the shaded strip (n.o.): no
onset observed, which is not a measured 0~K. Dashed line and grey band: the threshold from the 22
lattice samples, 0.883, and the range of cuts that classify them equally (0.874 to 0.893). Fifteen
conditions have tilted cells of their own; pale symbols take the tilt factor of a neighbouring cell
(twelve); bulk above 14~GPa does not tilt (five). The Sm film (41~K) is shown with the error bar of its untilted
estimate, $\pm0.053$, as a scale (the error was not recomputed with the tilt), and with its value in the mixed
arrangement (open diamond); circled, the five conditions with onsets under 30~K that lie above it, four of the 31 and
the Osada La film. (b) Calibrated exchange of the six lanthanide films untilted and tilted, layered and mixed, with the
measured onsets (\no, none observed); untilted layered values with their error; dashed, the tilted
threshold; orange band, the four of the 31 with onsets under 30~K that lie above the tilted layered Sm
film (0.855 to 0.874). (c) Conditions misplaced when the threshold is placed on seven of the eight
series and the eighth is predicted: pooled over the 32 conditions and split by series type (31 in
brackets), and the mean error rate over the eight series, which counts each series once. Dotted:
predicting an onset of 30~K or more for every condition (14 misplaced; 41\%). Shaded: $\ap$ alone, the
lattice benchmark. Values in Supplemental Tables~\ref{S-tab:loso} and \ref{S-tab:nine}.}
\label{fig:three}
\end{figure*}

We tested, as a hypothesis with a condition set in advance, a single threshold in a calculated interlayer
exchange: a mix of a cluster singlet-triplet splitting and a DFT$+U$ energy, with one weight fixed by three
RIXS measurements \cite{zhong2025,zhong2026,chen2024rixs} and a calibration error of 0.05, relative to the RIXS
reference film (Supplemental Sec.~\ref{S-s:cal}). In untilted cells a threshold placed on the 22 lattice samples
separates the two onset classes in the original test of nine films, although the order within each class is not
reproduced (the 20~K Dy film lies below the 10~K Eu film; Supplemental Sec.~\ref{S-s:thr}), and the condition we set
before the test, that the Y film and the Pr and Nd films lie on opposite sides of it by more than their errors, was not
met (Supplemental Sec.~\ref{S-s:test}). The tilt removes the separation. With a tilt correction for every condition
(15 from tilted cells of their own, 12 from a neighbouring cell, none for the five bulk conditions above 14~GPa;
Supplemental Sec.~\ref{S-s:tilt}), the 41~K Sm film falls below conditions with onsets under 30~K in both arrangements
of La and Sm, by less than the calibration error (Fig.~\ref{fig:three}a,b). Held out by series, the exchange misplaces
3 or 4 of 32 conditions against 6 for $\ap$ alone. Counting each series once, the comparison has two sides
(Fig.~\ref{fig:three}c; Supplemental Table~\ref{S-tab:loso}). The untilted exchange does worse than $\ap$, a mean error
rate of 20\% per series against 14\%. The exchange with the tilt does better, 8\% with the lanthanide films layered and
7\% with them mixed, when the Sr films are a compensated charge; with Sr placed explicitly on a rock-salt site the two
rates are 16\% and 11\% (7 and 4 of 32). The tilted exchange thus improves the classification of held-out series on
this data set. It does not identify a universal threshold: it places the 41~K Sm film on the wrong side in both
arrangements, by less than the calibration error, and whether it beats the in-plane lattice constant depends on how
the Sr films and the arrangement of the cations are modelled. That is a
statement about the model, not a demonstration that the interlayer exchange cannot control superconductivity.

\section{Tests}\label{sec:tests}

The structural prediction compares two compositions at one lattice, so the measurements form a sequence in which each
step decides how the next is read: first establish which bilayer a film contains, then compare its mean inner bond
with a reference at the same lattice, then resolve its two inner bonds. Bond lengths inside the cell of a film are rarely
measured (Sec.~\ref{sec:bg_routes}), so each step states the precision it needs. The interlayer exchange and the
recorded forecasts test the secondary analysis.

\subsection{Step 1: which bilayer is present}

For the Eu, Dy and Y films, $c$ should be determined from several 00$\ell$ reflections, and the composition and
stacking checked locally, by atomic-resolution imaging with compositional mapping (for example scanning transmission
electron microscopy with energy-loss or x-ray spectroscopy) through the thickness of the film. Several reflections
alone do not establish stoichiometry: a film with excess lanthanide on the rock-salt sites and a stoichiometric film
with a different $c$ can both give a consistent set of 00$\ell$ positions, and only the local measurement tells which.
The outcome selects the calculation to compare with: a stoichiometric bilayer at the reported $c$
(Table~\ref{tab:robust}), a stoichiometric bilayer at another $c$ (Sec.~\ref{sec:caxis}), a lanthanide-rich one, for
which the contrast is larger (LaY$_2$Ni$_2$O$_7$, $+0.084$~\AA), or an intergrown film, which is not at the imposed
lattice and needs a model of its own.

\subsection{Step 2: the mean inner bond against a matched reference}

Averaged over the two Ni of a bilayer, the inner apical bond of the Y film is 1.96~\AA\ in stoichiometric models and
2.02~\AA\ in a Y-rich one, against 1.932~\AA\ for \LNO\ compressed to the same lattice, a difference of 0.029 to
0.033~\AA\ in PBE and 0.031 to 0.034~\AA\ in the PBEsol checks on the production mesh (Sec.~\ref{sec:robust}); along the
series, on that mesh, it is 0.014~\AA\ for Pr rising to 0.036~\AA\ for Dy and Y (Table~\ref{tab:series}). What is
measured is the difference between the film and a reference, so the target is a standard uncertainty of 0.01~\AA\ on
that difference, not on each refinement separately: it places the smallest computed contrast about three standard
deviations from zero. The Pr and Nd films, at 0.014 to 0.018~\AA, would need 0.005~\AA. This measurement does not need
to know how the small ions are arranged, since the arrangement changes the mean by 0.001~\AA.

The reference must match the film in both lattice constants, or its residual mismatch must be measured and its effect
bounded; a pressurised crystal matched only in $c$ is a near-match control. The near match of Fig.~\ref{fig:one}a gives
the size of such an effect: bulk at 18~GPa (3.733 and 19.90~\AA) and \LNO\ at the exact lattice of the Y film (3.75 and
19.85~\AA) differ in the calculation by 0.002~\AA\ in the mean inner bond and 0.003~\AA\ in the plane spacing
(Table~\ref{tab:struct}), well below the contrast. A measured reference should carry a bound of this kind for its own
mismatch.

\subsection{Step 3: the two inner bonds}

If the small ions collect in one rock-salt layer, the two inner bonds within one column differ by 0.07 (Sm, Eu) to
0.10~\AA\ (Dy), 0.088~\AA\ for Y at converged $k$; in the mixed arrangement the inner bonds of the two inequivalent
columns differ by 0.013~\AA\ (Table~\ref{tab:struct}). A standard uncertainty of 0.02~\AA\ on the difference between
the two inner bonds of one Ni--O--Ni column separates the two arrangements. The assignment to one column is part of the
test: two inner bond lengths that are resolved but not assigned to the same column do not establish that the small
ions are layered. Resolving the within-column split, or two inequivalent NiO$_2$ planes that differ by 0.1 to 0.2
electrons in $\dx$, tests the arrangement and not the compression. The 008 reflection, 1.3 to 1.9 times stronger in layered Sm, Eu and Dy films and
2.5 times in the Y film, where it is weak (1\% of 0010), is an indirect check once the stacking is known.

\subsection{Interlayer exchange}

RIXS on La and Y films of characterised composition tests the secondary analysis. Relative to the RIXS reference film,
the calibrated exchange of the Y film is 0.850 if the small ions are layered and 0.90 if they are mixed in untilted
cells, each $\pm0.06$. With the tilt it is 0.789 (layered) and 0.870 (mixed) on the scale of the untilted reference
film used for the threshold (Supplemental Table~\ref{S-tab:nine}). A measurement compares two real films, both
tilted, and the number to test is their ratio: with each part referred to the tilted reference film, which is 0.945 on
the untilted scale, the Y film is 0.836 (layered) and 0.920 (mixed) of the reference film
(Supplemental Sec.~\ref{S-s:tilt}). The arrangement changes this ratio by 0.08, more than the calibration error, so the
measurement should be made on a film whose arrangement is known, or compared with both values; the measured ratio is
needed to about 0.03. A Y film
with the exchange of the RIXS reference film would refute the threshold as the reason for its lost onset. A lower
ratio would support the calculated trend but would not exclude disorder. The interlayer exchange of bulk at 18~GPa is
predicted at $0.96\pm0.05$ of that of the film on \SLAO, not larger.

\subsection{Recorded predictions}\label{sec:recorded}

Three predictions for samples not yet measured were fixed from untilted cells and time-stamped on 30 November 2026,
before the calculations that check them: (i) the Y film has an onset of 30~K or more at 15 and 20~GPa; (ii) the Sr
film at $x=0.38$, which has no onset at ambient pressure, superconducts again under pressure and is decided
superconducting at 20 to 25~GPa; (iii) a La film at $\ap=3.69$ to 3.72~\AA\ is superconducting, with an onset no higher
than that of a film on \SLAO\ of the same growth. Supplemental Sec.~\ref{S-s:forecast} gives them as recorded, with
their failure criteria, the rule for scoring (ii) that we fixed before any measurement, and the versions revised
afterwards with the tilt. A future measurement can refute a recorded version while remaining compatible with its
revision; the record decides whether the method predicted.

\section{Limits}

The structural comparison rests on stoichiometric cells at imposed lattice constants. \CscanLimit{} \BulkTiltLimit{} The La and $Ln$
arrangements compared are two ordered limits in one cell size, and the bonds of the two planes were computed separately
for the layered Sm, Eu, Dy and Y films only. The relaxations of the main comparison are not spin-polarized;
\AFMLimit{} The spin-density wave observed in bulk at ambient pressure \cite{chen2024rixs} needs a larger cell and was
not tested. \PseudoLimit{} The $4f$ electrons are in the core, which fixes Eu as Eu$^{3+}$; Eu$^{2+}$ would add holes as
Sr does, and the Eu film is the one out of order in the series. Oxygen content, which changes $\Tc$ by 10 to 25~K at a
fixed lattice, is not included, and nothing here tells an intrinsic loss of $\Tc$ from a worse film.

The secondary analysis has limits of its own. The exchange is an empirical mix of two calculations, tested on three
measured ratios that did not fix it and not under pressure; its error, 0.05 to 0.06, is as large as or larger than the
distance of seven of the nine films of the original test from the threshold, and its $+U$ part is an energy of
ferromagnetic planes that contains band energy (Supplemental Sec.~\ref{S-s:cal}). Onsets are defined differently
between sources, two bulk labels depend on which resistance run of the source is followed (Sec.~\ref{sec:set}), and 18
of the 22 lattices are interpolated in pressure or estimated (Table~\ref{tab:all}). The
fillings and cluster exchanges of the samples are those of untilted cells, twelve of the 32 conditions take their tilt
correction from a neighbouring cell, and Sr is a compensated charge in the main counts.

\begin{table*}[t]
\centering
\caption{The 32 conditions. $P$: pressure. Lattice: m measured at the conditions of the onset; i measured, interpolated
in pressure; s scaled from the compression of \LNO; k ambient lattice with a compressibility; a assumed
($c$ of another film, or the lattice of the undoped film for Sr). Onset: \no, no onset observed down to
the lowest temperature measured. Cluster, $+U$ and calibrated exchange relative to the RIXS reference
film; calibration error 0.05. $n_x$: effective $\dx$ filling per Ni. Last column: samples on the wrong side of 0.891 for an onset of 30~K or
more. Above the line: the 22 lattice samples, evaluated on surfaces fitted to \LNO\ cells in
$(\ap,c)$. Below: the ten films at $\ap=3.75$~\AA, each in its own cell (lanthanide films layered, Sr
as charge), except the Osada La film, which is evaluated on the \LNO\ surfaces at its lattice; its
$+U$ part is the value that gives its calibrated exchange.}
\label{tab:all}
\footnotesize
\setlength{\tabcolsep}{3pt}
\begin{tabular}{lccccccccccc}
\toprule
sample & $P$ (GPa) & $\ap$ (\AA) & $c$ (\AA) & lattice & onset (K) & source & cluster & $+U$ & calibrated & $n_x$ & \\
\midrule
\LNO\ bulk & 0.0 & 3.837 & 20.53 & i & \no & \cite{li2025nsr} & 0.938 & 0.622 & 0.772 & 0.590 & \\
\LNO\ bulk & 4.9 & 3.792 & 20.24 & i & \no & \cite{li2025nsr} & 1.032 & 0.676 & 0.844 & 0.593 & \\
\LNO\ bulk & 8.4 & 3.774 & 20.16 & i & \no & \cite{li2025nsr} & 1.066 & 0.711 & 0.879 & 0.590 & \\
\LNO\ bulk & 10.6 & 3.768 & 20.09 & i & 8 & \cite{li2025nsr} & 1.085 & 0.705 & 0.885 & 0.595 & \\
\LNO\ bulk & 14.0 & 3.753 & 20.02 & i & 80 & \cite{sun2023} & 1.115 & 0.740 & 0.917 & 0.592 & \\
\LNO\ bulk & 18.0 & 3.733 & 19.90 & i & 83 & \cite{li2025nsr} & 1.162 & 0.779 & 0.960 & 0.591 & \\
\LNO\ bulk & 21.4 & 3.716 & 19.77 & i & 73 & \cite{li2025nsr} & 1.207 & 0.795 & 0.990 & 0.595 & \\
\LNO\ bulk & 22.0 & 3.714 & 19.76 & i & 76 & \cite{li2025nsr} & 1.214 & 0.798 & 0.995 & 0.595 & \\
La$_2$PrNi$_2$O$_7$ bulk & 0.0 & 3.827 & 20.41 & m & \no & \cite{wang2024} & 0.966 & 0.609 & 0.778 & 0.598 & \\
La$_2$PrNi$_2$O$_7$ bulk & 8.0 & 3.767 & 20.05 & s & 21.4 & \cite{wang2024} & 1.093 & 0.696 & 0.884 & 0.598 & \\
La$_2$PrNi$_2$O$_7$ bulk & 12.0 & 3.755 & 19.92 & s & 66 & \cite{wang2024} & 1.129 & 0.689 & 0.897 & 0.606 & \\
La$_2$PrNi$_2$O$_7$ bulk & 15.0 & 3.737 & 19.89 & s & 78 & \cite{wang2024} & 1.157 & 0.753 & 0.944 & 0.596 & \\
La$_2$PrNi$_2$O$_7$ bulk & 19.0 & 3.718 & 19.75 & s & 82 & \cite{wang2024} & 1.210 & 0.773 & 0.980 & 0.600 & \\
\LNO\ film on LaAlO$_3$ & 0.0 & 3.815 & 20.58 & m & \no & \cite{commphys2025} & 0.955 & 0.718 & 0.830 & 0.567 & \\
\LNO\ film on NdGaO$_3$ & 0.0 & 3.855 & 20.41 & m & \no & \cite{commphys2025} & 0.935 & 0.503 & 0.707 & 0.619 & \\
\LNO\ film on LaAlO$_3$ & 20.0 & 3.751 & 20.25 & k & 60 & \cite{commphys2025} & 1.081 & 0.842 & 0.955 & 0.560 & \\
\LNO\ film on NdGaO$_3$ & 20.0 & 3.791 & 20.08 & k & 40 & \cite{commphys2025} & 1.058 & 0.608 & 0.821 & 0.613 & no\\
La$_{3-x}$Pr$_x$Ni$_2$O$_7$ film on \SLAO\ & 0.0 & 3.750 & 20.78 & m & 30 & \cite{li2026nc} & 1.000 & 0.993 & 0.996 & 0.491 & \\
La$_{3-x}$Pr$_x$Ni$_2$O$_7$ film on \SLAO\ & 7.0 & 3.728 & 20.66 & k & 48 & \cite{li2026nc} & 1.044 & 1.044 & 1.044 & 0.489 & \\
La$_{3-x}$Pr$_x$Ni$_2$O$_7$ film on \SLAO\ & 13.0 & 3.708 & 20.56 & k & 43 & \cite{li2026nc} & 1.084 & 1.090 & 1.088 & 0.487 & \\
La$_2$PrNi$_2$O$_7$ film on LaAlO$_3$ & 0.0 & 3.787 & 20.58 & a & 12 & \cite{tarn2025} & 0.987 & 0.817 & 0.897 & 0.545 & no\\
(La,Pr)$_3$Ni$_2$O$_7$ film on \SLAO\ & 0.0 & 3.756 & 20.78 & a & 63 & \cite{zhou2026} & 0.993 & 0.974 & 0.983 & 0.496 & \\
\midrule
Pr & 0.0 & 3.750 & 20.72 & m & 47 & \cite{osada2026} & 0.960 & 0.963 & 0.961 & 0.491 & \\
Nd & 0.0 & 3.750 & 20.68 & m & 42 & \cite{osada2026} & 0.939 & 0.948 & 0.944 & 0.491 & \\
Sm & 0.0 & 3.750 & 20.50 & m & 41 & \cite{osada2026} & 0.928 & 0.913 & 0.920 & 0.500 & \\
Eu & 0.0 & 3.750 & 20.10 & m & 10 & \cite{osada2026} & 0.972 & 0.803 & 0.883 & 0.553 & \\
Dy & 0.0 & 3.750 & 20.05 & m & 20 & \cite{osada2026} & 0.938 & 0.792 & 0.861 & 0.544 & \\
Y & 0.0 & 3.750 & 19.85 & m & \no & \cite{osada2026} & 0.989 & 0.725 & 0.850 & 0.577 & \\
Sr $x=$ 0.09 & 0.0 & 3.750 & 20.78 & a & 45 & \cite{hao2025,wang2025sr} & 1.012 & 0.957 & 0.983 & 0.471 & \\
Sr $x=$ 0.21 & 0.0 & 3.750 & 20.78 & a & 35 & \cite{hao2025,wang2025sr} & 1.034 & 0.866 & 0.945 & 0.461 & \\
Sr $x=$ 0.38 & 0.0 & 3.750 & 20.78 & a & \no & \cite{hao2025,wang2025sr} & 1.064 & 0.644 & 0.843 & 0.448 & \\
La (Osada) & 0.0 & 3.750 & 20.87 & m & \no & \cite{osada2026} & 0.987 & 1.050 & 1.020 & 0.477 & no\\
\bottomrule
\end{tabular}
\end{table*}

\section{Conclusion}

A small ion on the rock-salt site and pressure shorten $c$ in different places. The lattice constants fix the sum of
the bilayer and the rock-salt block and leave its division, and the bonds within the bilayer, to the composition. At
identical imposed lattice constants the Y film has a rock-salt block 0.137~\AA\ thinner and a bilayer 0.137~\AA\
thicker than \LNO; 0.042~\AA\ of the extra thickness is in the Ni--Ni spacing and 0.095~\AA\ in the two outer apical
bonds projected on $c$. Its mean inner apical bond is 0.032~\AA\ longer: it stays near 1.96~\AA\
where that of \LNO\ falls to 1.932~\AA, as in the untilted bulk reference under pressure. Within the bilayer of the film the short bond is the outer
one whose oxygen has La beyond it, 2.066~\AA. Compressed at fixed composition, either compound puts more than nine tenths of the
contraction into its bilayer; the composition sets the thickness of the block. The contrast in the mean inner bond is 0.029 to
0.033~\AA\ in converged non-magnetic PBE for either arrangement of the ions, with or without the tilt. It keeps its
sign and scale, 0.031 to 0.044~\AA\ on the production mesh, in PBEsol, with one consistent family of potentials and in
the tested magnetic relaxations, where it is largest; it \CscanConcl{} and grows with excess lanthanide. The comparison is exact in the calculation and
only near in experiment, and whether the reported $c$ of the Y film is that of a stoichiometric bilayer is the open
input.

As a separate and secondary test, across 32 conditions no lattice variable carries a threshold for an onset of 30~K
from one series of samples to another. An interlayer exchange calibrated on RIXS, with the tilt included, classifies
held-out series better than the in-plane lattice constant when the Sr films are a compensated charge (8 or 7\% against
14\% per series), but it places the 41~K Sm film below conditions with onsets under 30~K, and the comparison depends
on the model of the Sr films and of the cation arrangement: this calibrated model does not identify a universal
threshold. The structural difference does not by
itself explain the missing onset of the Y film.

It is a specific prediction, tested in order: establish which bilayer a film contains, from several 00$\ell$
reflections and local maps of stacking and composition; then measure the difference of its mean inner bond from a
reference at the same lattice to 0.01~\AA; then resolve the two inner bonds of one column to 0.02~\AA. At fixed lattice
constants, composition redistributes thickness between the rock-salt block and the bilayer, while local cation order
can split the two inner bonds, by 0.088~\AA\ in the layered arrangement, without appreciably changing their mean.

\paragraph{Data availability.} The reproducibility archive is part of this submission (folder
\texttt{archive/}). It contains the relaxed coordinates of every cell in the structural comparison
(Tables~\ref{tab:struct}, \ref{tab:series} and \ref{tab:robust}\CscanArch{}), the pseudopotential file
names with their library versions and MD5 and SHA-256 checksums, a provenance table for each of the 32
conditions (lattice and onset with their sources, the cell used, and whether its tilt correction is its
own, assigned or absent), and a command sequence that regenerates Fig.~\ref{fig:one} and
Tables~\ref{tab:struct} and \ref{tab:robust} from the relaxed cells. It also holds the scripts for every other
number, table and figure with the files they read, so that they rerun from the archive, including the cluster
Hamiltonian and its parameters, the Wannier windows and projections, the fits and the tests with series held
out; charge densities and wavefunctions are not included. The three recorded predictions, the script
and its outputs were time-stamped with OpenTimestamps on 30 November 2026 at 11:57~UTC (Bitcoin block
978221; the SHA-256 of the predictions file begins 91f123db); later checks, including the scoring rule
for prediction (ii) (Supplemental Sec.~\ref{S-s:forecast}), are kept in a separate dated file.

\paragraph{Acknowledgments.} P.-S.H. is supported by the Department of Mathematics, King's College London.

\paragraph{Use of AI.} The AI models Claude Opus 5.5 and Claude Fable 5.2 (Anthropic) assisted in the
simulations and in the writing of this paper. The author takes full responsibility for the content.

\appendix
\renewcommand{\thesection}{\Alph{section}}

\section{Hall coefficient}\label{app:hall}

Osada \emph{et al.}\ \cite{osada2026} report the Hall coefficient at 60~K: about $+0.1$ for La, near
zero for Pr, $-0.4$ for Eu and Dy and $-0.75$ for Y, in $10^{-3}$~cm$^3$/C. Computed from the Wannier
models in Boltzmann theory with one relaxation time for all bands ($192\times192\times8$ $k$ points), it is
$+0.09$ for the RIXS reference film, close to the $+0.1$ measured for the Osada La film, and stays between $+0.08$ and $+0.09$ for all seven films. The
electron and hole sheets nearly compensate, and the tilt does not change this ($+0.04$ to $+0.06$ in
tilted 24-atom models, accurate to about 0.03). The small value is a difference of two large terms, so
it depends on how the two sheets scatter. With a lifetime on the electron-like sheet $\rho$ times that
on the hole-like sheet, the coefficient of every film crosses zero at $\rho=1.15$ and reaches $-0.4$ at
$\rho=1.8$ and $-0.75$ at $\rho=2.9$. Scattering on the $\dz$ or $\dx$ orbitals does not give such a
ratio; scattering on the plane next to La does, in the layered cells only, but we know no reason why
that plane should scatter more. Bands computed with $U=2$~eV in the non-magnetic state give the same.
Until the measured trend is reproduced, the fillings of the films with small ions are not confirmed by
experiment.

\section{The 32 conditions}\label{app:all}

Table~\ref{tab:all} lists the conditions, their lattices and sources, and the quantities computed for
them; the archive holds the same list as a provenance table, with the cell and tilt correction of each. The 32
conditions are not 32 independent specimens. They come from 18 specimens or pressure series: 19 conditions are
pressure points in five pressure series (bulk \LNO\ from one group, 7; bulk La$_2$PrNi$_2$O$_7$, 5; the \LNO\ films on
LaAlO$_3$ and on NdGaO$_3$, 2 each; the (La,Pr) film on \SLAO, 3), and 13 are single conditions. We count a pressure
series as one specimen, since the sources do not always say whether one piece or several were measured. The onsets of
bulk \LNO\ at 8.4 and 10.6~GPa are those of one resistance run of Ref.~\cite{li2025nsr} (Sec.~\ref{sec:set}).

\clearpage
\onecolumn
\newgeometry{margin=2.2cm,twocolumn=false}
\setcounter{section}{0}\setcounter{subsection}{0}\setcounter{figure}{0}\setcounter{table}{0}
\renewcommand{\thesection}{S\arabic{section}}
\renewcommand{\thesubsection}{\thesection.\arabic{subsection}}
\makeatletter\renewcommand{\p@subsection}{}\makeatother
\renewcommand{\thetable}{S\Roman{table}}
\renewcommand{\thefigure}{S\arabic{figure}}
\renewcommand{\theHsection}{S\arabic{section}}
\renewcommand{\theHsubsection}{S\arabic{section}.\arabic{subsection}}
\renewcommand{\theHtable}{S\arabic{table}}
\renewcommand{\theHfigure}{S\arabic{figure}}
\setlength{\parskip}{3pt}
\begin{center}
{\Large\bfseries Supplemental Material}
\end{center}
\phantomsection\addcontentsline{toc}{section}{Supplemental Material}

This Supplemental Material holds the secondary analysis of the main text, the classification of onsets, in full:
the interlayer exchange that Sec.~\ref{sec:exchange} summarises in the text and in Fig.~\ref{fig:three}, with
its two estimates and their calibration (Sec.~\ref{S-s:cal}), the threshold in untilted cells with the count against the
weight (Sec.~\ref{S-s:thr}), the tilt correction for every condition (Sec.~\ref{S-s:tilt}), the test set in advance
(Sec.~\ref{S-s:test}), chemical against physical pressure in the exchange (Sec.~\ref{S-s:chem}) and the exchange as a line
in two variables (Sec.~\ref{S-s:line}); the fits for the size of the onset temperature $\Tc$, with a sensitivity fit that treats non-detections
as upper bounds (Sec.~\ref{S-s:size}); the three recorded predictions as recorded, with their scoring and the versions
revised afterwards (Sec.~\ref{S-s:forecast}); the tests with each series held out, series by series
(Sec.~\ref{S-s:loso}); and other cuts in the onset (Sec.~\ref{S-s:cuts}). Section, figure and table numbers without an S
refer to the main text. None of these parts changes a conclusion of the main text, and none bears on its structural
result.

\section{Two estimates and a calibration}\label{S-s:cal}

The interlayer exchange has been measured by resonant inelastic x-ray scattering (RIXS) in films on
three substrates and at three Sr contents $x$ (La$_{3-x}$Sr$_x$Ni$_2$O$_7$), and in bulk at ambient pressure
\cite{zhong2025,zhong2026,chen2024rixs}. Relative to the RIXS reference film the measured values are
0.86 (film on LaAlO$_3$), 0.79 (bulk) and at most 0.55 (film on SrTiO$_3$), and 1.00, 1.00 and at most
0.79 for $x=0.09$, 0.21 and 0.38. We estimate the exchange in two ways. The first is the exact
singlet-triplet splitting of a Ni$_2$O$_{11}$ cluster with the hoppings and levels of the Wannier model:
the $\dz$ orbitals of the two Ni and the 2p orbitals of the eleven O, two holes, on-site repulsions $U_d=8$~eV on $\dz$ and $U_p=4$~eV on O, and the charge-transfer energy raised by 2~eV over its Wannier value. The second is the
DFT$+U$ energy difference between parallel and antiparallel alignment of the two planes of a bilayer,
with ferromagnetic planes (a Hubbard repulsion $U=2$~eV on Ni $3d$, the value above which the measured spin-density wave is
not reproduced \cite{yi2025}), on a mesh of $8\times8\times8$ $k$ points in the 12-atom cell (within 3\% of $10\times10\times10$; with plane-wave cutoffs of 50 and 400~Ry the ratio of the Y film to the RIXS reference film changes by
less than 0.001).

\begin{figure}[h]
\centering
\includegraphics[width=0.82\linewidth]{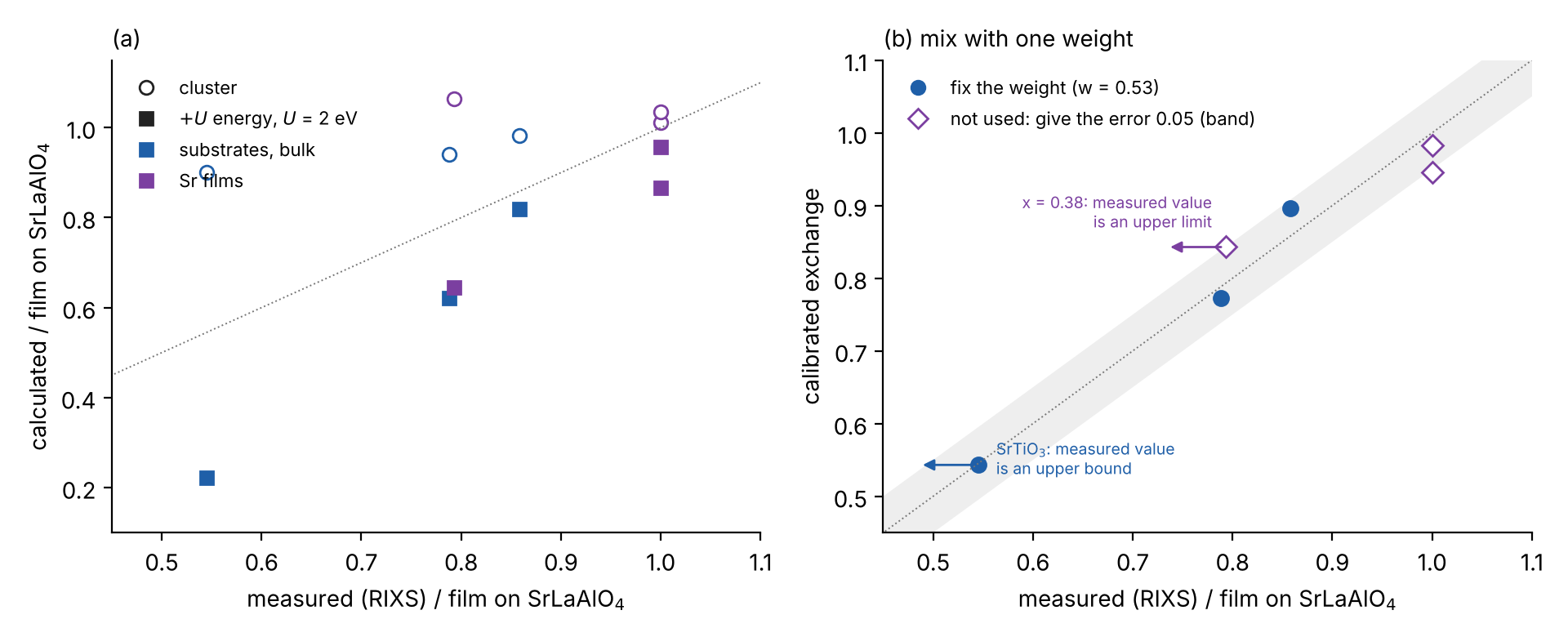}
\caption{(a) Interlayer exchange relative to the RIXS reference film, calculated against measured, for
the cluster and for the $+U$ energy. (b) The mix with one weight fixed by the three undoped samples
(filled). The three Sr films (open), not used for the weight, give the calibration error 0.05 (band);
the values measured at $x=0.38$ and on SrTiO$_3$ are upper limits (arrows).}
\label{S-fig:cal}
\end{figure}

Neither estimate
reproduces the measured ratios (Fig.~\ref{S-fig:cal}a). The cluster exchange varies too little, 0.90 to
0.98 across the three lattices, and the $+U$ energy too much, 0.22 to 0.82; they err in opposite
directions for every sample. The $+U$ energy is a difference between two metallic states and contains
band energy besides superexchange; its moment is not fixed, and divided by the square of the moment its
fall with Sr nearly disappears, while that with the substrate does not. By the magnetic force theorem it
is an interlayer exchange of the $\dz$ electrons to within 5\% for the RIXS reference film and 1\% for the Y film
(224 and 170~meV, against 236 and 171~meV from the total energies), but the moments are not rigid, and the
decomposition into pairs of Ni depends on the reference state.

A mix with one weight $w$, $r=(1-w)\,r_{\rm cluster}+w\,r_{+U}$, was fixed by the three undoped samples alone, $w=0.53$; here $r_{\rm cluster}$ and $r_{+U}$ are the two estimates relative to the RIXS reference film, and $r$ is the calibrated exchange. It reproduces those to 0.002, 0.016 and 0.039 and the three Sr contents, which were not
used, to 0.02, 0.06 and 0.05, a root-mean-square (rms) error of 0.05 (Fig.~\ref{S-fig:cal}b). With Sr placed explicitly
instead of as a charge the three residuals are $-0.03$, $-0.10$ and $-0.02$, the last within the upper
limit, and the rms is 0.06. The RIXS papers quote no error on the exchange, and two of the six values
are upper limits: that on SrTiO$_3$, which enters $w$, and that at $x=0.38$. With an assumed relative
error on each measured value and $w$ refitted in each of 20000 draws, $w=0.53\pm0.08$ for 5\% (0.37 to
0.67 at 95\%) and $\pm0.16$ for 10\%; the 22 lattice samples keep at most two misplaced in all draws at
5\% and in 89\% at 10\%, and all 31 in 88\% and 57\%. Treated as a bound, the value on SrTiO$_3$ raises
$w$ to $0.58\pm0.13$ at 5\%, with 86\% and 64\%. The rms error is an error scale for one calculated
ratio and not a confidence interval for a threshold. Because a threshold is unchanged by any monotonic
rescaling, the calibration enters the tests only through $w$. Bulk at 18~GPa comes out at 0.96 of the RIXS
reference film. No measurement exists under pressure, and this number is the least tested.

\section{Untilted cells: a threshold on 22 samples, tested on the films}\label{S-s:thr}

The procedure has three steps: the weight from the three undoped samples, a threshold from the 22
samples in which only the lattice changes, and a test on the films at one in-plane lattice, which were
not used. Before the test we set one condition for calling the threshold established: that the Y film
and the Pr and Nd films lie on opposite sides of it by more than their errors.

Among samples with onsets of 30~K or more, the onset does not rise with the calibrated exchange. The
film on \SLAO\ has as much interlayer exchange as bulk at 18~GPa, within the error, and half its onset.
The calibrated exchange alone does not account for the observed onset temperatures.

A threshold at 0.891 puts 20 of the 22 lattice samples on the observed side of an onset of 30~K. Its
window, 0.885 to 0.897, is a range of cuts that classify the 22 equally, and the rule that selects it is the one of
Sec.~\ref{sec:mstat}: among the cuts that misplace the fewest of the 22, the lowest unbroken run, bounded by the
sample values that enclose it, with the threshold at its midpoint. The rule matters here because a second run,
0.897 to 0.917, does as well; it places the nine films in the same way (Sec.~\ref{S-s:weight}), so the test below does
not depend on the choice. With a series held out the threshold is instead the mean of all optimal cuts. In the units of the
measurement the threshold is 40~meV. The two misplaced samples, the film on NdGaO$_3$ at 20~GPa (0.82,
40~K) and the La$_2$PrNi$_2$O$_7$ film on LaAlO$_3$ (0.90, 12~K), are among the ten whose lattice is
estimated rather than measured or interpolated (Table~\ref{tab:all}).

The nine films of the original test fall on the observed side (Table~\ref{S-tab:nine}): 0.92 to 0.98 for
Pr, Nd, Sm and Sr up to $x=0.21$, and 0.84 to 0.88 for Eu, Dy, Y and Sr at 0.38. This is less than
nine tests. The lanthanide films are one series, in which $c$ alone gives the order, and the Sr films
another; what is tested is whether each series crosses at the level set by the 22 samples, which is two
crossings. Within each side the order is not reproduced: the Dy film (20~K) lies below the Eu film
(10~K). The Osada La film, the tenth film at this lattice, lies at 1.02 with no onset and is misplaced:
29 of 32 on the observed side (29 of 31 without it). With each series held out the calibrated exchange
misplaces 4 of 32 (3 of 31). It does not bring the series in which the lattice changes to one level
better than the in-plane lattice does: there it misplaces three conditions against one. The $+U$ part
alone misplaces 9 of 31 and the cluster part alone 11. The count against the weight is in Sec.~\ref{S-s:weight}.

\begin{table}[h]
\centering
\caption{Calibrated interlayer exchange of the ten films at $\ap=3.75$~\AA\ relative to the RIXS
reference film, its error, and the distance from the threshold (0.891). Lanthanide films:
stoichiometric, layered arrangement. The error combines in quadrature the calibration error, 0.05; the
error of the $k$ mesh; and, for the lanthanide films, $w$ times half the range of the $+U$ part over the
three cells computed. Tilted: with the tilt correction (own tilted cells for the six lanthanide films;
the factor of the RIXS reference film for the Sr films and the Osada La film), still relative to the untilted
reference film, which is itself 0.945 with its tilt (Sec.~\ref{S-s:tilt}), and the distance from the
threshold of that set (0.883); the error was not recomputed. Mixed: the tilted value with the lanthanide
films in the mixed arrangement (Eu and Dy with their own ions). Sr films as a compensated charge; with
explicit Sr they are 0.966, 0.905 and 0.769 untilted and 0.912, 0.854 and 0.724 tilted
(Sec.~\ref{S-s:tilt}). The Osada La film was not in the original test.}
\label{S-tab:nine}
\footnotesize
\setlength{\tabcolsep}{3pt}
\resizebox{0.8\linewidth}{!}{\begin{tabular}{lccccccc}
\toprule
film & onset (K) & exchange & error & distance & tilted & distance & mixed\\
\midrule
Sr, $x=0.09$ & 45 & 0.983 & 0.052 & $+0.092$ & 0.929 & $+0.046$ & --\\
Pr & 47 & 0.961 & 0.053 & $+0.070$ & 0.906 & $+0.023$ & 0.905\\
Sr, $x=0.21$ & 35 & 0.945 & 0.052 & $+0.054$ & 0.893 & $+0.009$ & --\\
Nd & 42 & 0.944 & 0.052 & $+0.053$ & 0.881 & $-0.002$ & 0.890\\
Sm & 41 & 0.920 & 0.053 & $+0.029$ & 0.853 & $-0.030$ & 0.874\\
Eu & 10 & 0.883 & 0.055 & $-0.008$ & 0.832 & $-0.051$ & 0.877\\
Dy & 20 & 0.861 & 0.060 & $-0.030$ & 0.793 & $-0.090$ & 0.868\\
Y & \no & 0.850 & 0.061 & $-0.041$ & 0.789 & $-0.094$ & 0.870\\
Sr, $x=0.38$ & \no & 0.843 & 0.051 & $-0.048$ & 0.794 & $-0.090$ & --\\
\midrule
Osada La & \no & 1.020 & -- & $+0.129$ & 0.965 & $+0.081$ & --\\
\bottomrule
\end{tabular}}
\end{table}

\subsection{The count against the weight}\label{S-s:weight}

\begin{figure}[h]
\centering
\includegraphics[width=0.55\linewidth]{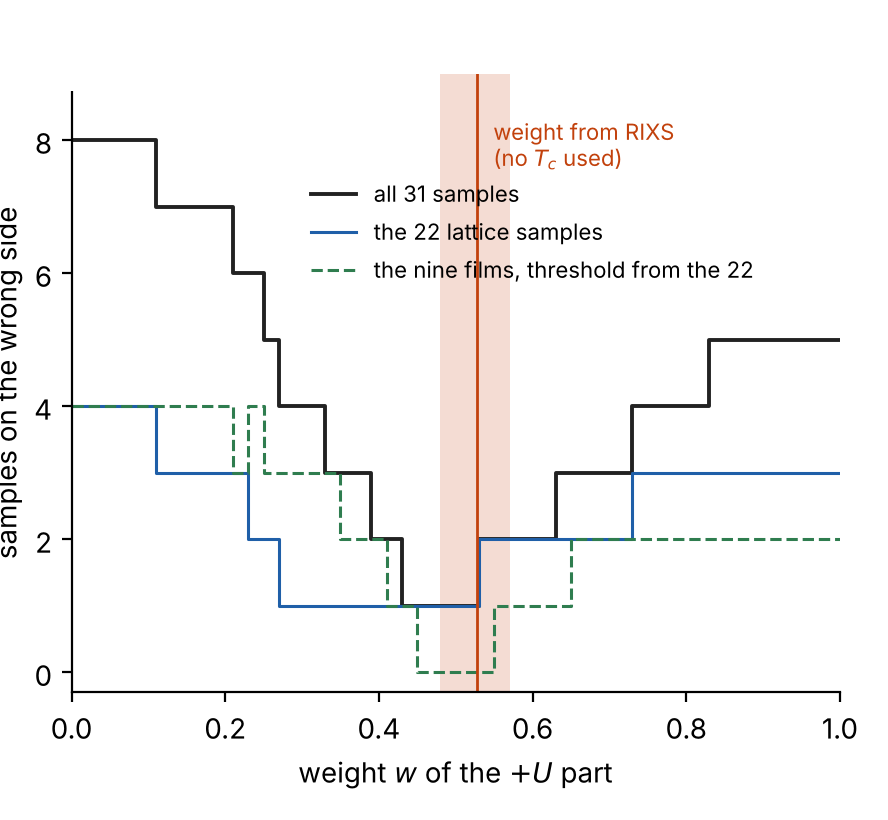}
\caption{Samples on the wrong side of the best single threshold (untilted cells, onset of 30~K or more)
against the weight $w$ of the $+U$ part in the calibrated exchange: all 31 samples, the 22 lattice
samples, and the nine films with the threshold from the 22. Line and band: the weight fixed by the
measured exchange, without any onset, and its range when one of the three samples is left out.}
\label{S-fig:weight}
\end{figure}

Figure~\ref{S-fig:weight} shows the number of samples on the wrong side of the best single threshold
(untilted cells) against the weight $w$ of the $+U$ part. On the 31 samples it is lowest, one, for $w$
between 0.44 and 0.52, and at most three between 0.34 and 0.72. The weight fixed by the measured
exchange, 0.53, was not chosen with any onset in view and lies at the upper edge of this minimum. On the
22 lattice samples, a second range of thresholds, 0.897 to 0.917, classifies them as well as the window
0.885 to 0.897 of the main text, with La$_2$PrNi$_2$O$_7$ at 12~GPa misplaced instead of the film on
LaAlO$_3$, and places the nine films in the same way. At $U=3.5$~eV, with the weight refitted by the same
rule (0.33), 21 of the 22 lattice samples are placed with the cut at 0.920. These scans are on the 31 conditions of the original set and were not repeated on the 32.

\section{With a tilt correction for every condition}\label{S-s:tilt}

The counts above, like the recorded predictions of Sec.~\ref{S-s:forecast}, use untilted cells. We
have since corrected every condition for the tilt: the cluster and $+U$ parts are multiplied by their
ratio in a tilted and an untilted 24-atom cell, and $n_z$, the effective number of $\dz$ electrons per Ni (Sec.~\ref{sec:wannier}), is shifted by its change, with $w$ kept at 0.527. This is not 32 tilted relaxations. Fifteen conditions have tilted cells of their own: the six
lanthanide films, the two films on \SLAO\ at ambient pressure, bulk \LNO\ at 8.4, 10.6 and 14~GPa,
La$_2$PrNi$_2$O$_7$ at 8 and 12~GPa, the La$_2$PrNi$_2$O$_7$ film on LaAlO$_3$ and the \LNO\ film on
LaAlO$_3$ at 20~GPa. Twelve take the ratio of a neighbouring cell: bulk \LNO\ at 0 and 4.9~GPa and
La$_2$PrNi$_2$O$_7$ at 0~GPa (from the 8.4 and 8~GPa cells), the \LNO\ films on LaAlO$_3$ and NdGaO$_3$
at ambient pressure and on NdGaO$_3$ at 20~GPa (from LaAlO$_3$-film cells), the (La,Pr) film at 7 and
13~GPa, the three Sr films and the Osada La film (from the RIXS reference film). Bulk above 14~GPa, five
conditions, does not tilt. Figure~\ref{fig:three}a marks the twelve. The tilt lowers the exchange of
the films at ambient pressure by 0.04 to 0.07 and that of bulk below 14~GPa by 0.004 to 0.023.

\emph{Normalization.} The denominator of every tilted value stays the RIXS reference film computed without tilt. The
tilted values are thus on the scale of the untilted ones, on which the threshold was first placed, and they are not
ratios of two tilted films. The reference film itself, 1 by definition without tilt, is 0.945 on this scale with its
own tilt factors (0.932 for the cluster part and 0.958 for the $+U$ part). A RIXS measurement compares two real films,
so the quantity to compare with it refers each part to the tilted reference film (\texttt{analysis/tilt\_normalization.py}).
On that scale the six lanthanide films are 0.958 (Pr), 0.932 (Nd), 0.903 (Sm), 0.881 (Eu), 0.839 (Dy) and 0.836 (Y)
in the layered arrangement and 0.957, 0.941, 0.924, 0.928, 0.918 and 0.920 in the mixed one, in place of the values
of Table~\ref{S-tab:nine}. The window of the 22 lattice samples becomes 0.927 to 0.948 and the threshold 0.938, and the
same conditions are misplaced, since every condition is rescaled by nearly the same factor. The classification below
does not depend on the denominator; a number quoted for a measurement does, and
Sec.~\ref{sec:tests} gives both for the Y film.

On the 22 lattice samples the tilt helps: the window becomes 0.874 to 0.893, and a threshold at its
middle, 0.883, misplaces only the film on NdGaO$_3$ at 20~GPa. On the films it does not. The Sm film,
with an onset of 41~K, comes to 0.853, below four of the 31 conditions with onsets under 30~K: bulk
\LNO\ at 10.6~GPa (0.874, 8~K) and 8.4~GPa (0.855, no onset), bulk La$_2$PrNi$_2$O$_7$ at 8~GPa
(0.868, 21.4~K) and the La$_2$PrNi$_2$O$_7$ film on LaAlO$_3$ (0.856, 12~K); the Osada La film, at
0.965, is a fifth. The labels of the first two depend on the run of their source (Sec.~\ref{S-s:runs}); the other three
do not. The Nd film (42~K) falls to 0.881, 0.002 below the threshold. Refitting $w$ on
tilted cells of the three samples that fix it gives 0.521 against 0.527 untilted, and no count changes.
With the threshold from the 22 the count is 28 of 32 (28 of 31), and with each series held out 4 of
32 (3 of 31). The nine films of the original test can still be separated by a cut of their own, between the Eu film (0.832) and
the Sm film (0.853); the Osada La film, at 0.965 with no onset observed, lies above any such cut, so the statement does
not extend to all ten films. The cut lies about 0.04 below the window of the lattice samples, within the
calibration error, so the films no longer confirm the level independently.

With the six lanthanide films in the mixed arrangement instead (tilted 24-atom cells, Eu and Dy with
their own ions), the films lie at 0.905 (Pr), 0.890 (Nd), 0.874 (Sm), 0.877 (Eu), 0.868 (Dy) and 0.870
(Y) (Table~\ref{S-tab:nine}). The Nd film is then placed and the Sm film is still misplaced, below the Eu
film (0.877, 10~K) and bulk \LNO\ at 10.6~GPa (0.874), by 0.003 and 0.0004; the Eu, Dy and Y films lie
0.007 to 0.016 below the threshold, well inside its error. The count is 29 of 32 with the threshold
from the 22 and 3 of 32 with each series held out (2 of 31). Which arrangement the films have is not
known (Sec.~\ref{sec:planes}), so the tilted model places the Sm film wrongly in both, and in either no
single threshold separates the Sm film from conditions with onsets under 30~K.

The Sr films are a compensated charge in all of the above. With Sr placed explicitly on a rock-salt
site (Sec.~\ref{sec:method}) their untilted exchange is 0.966, 0.905 and 0.769 for $x=0.09$, 0.21 and
0.38, and no untilted count changes. With the tilt they come to 0.912, 0.854 and 0.724, and the film at
$x=0.21$, with an onset of 35~K, falls below the threshold beside the Sm film. With each series held out
the tilted exchange then misplaces 7 of 32 with the lanthanide films layered and 4 of 32 with them mixed
(6 and 3 of 31). The correction rests on one ordered Sr site in untilted cells and is linear in $x$.

\section{The test set in advance, arrangement and composition}\label{S-s:test}

The condition set before the test was not met. Untilted, the Eu, Dy and Y films lie 0.008 to 0.041
below the threshold with errors of 0.055 to 0.061, and only for the layered arrangement
(Fig.~\ref{fig:three}b); in the mixed arrangement the $+U$ part of the three stays at 0.82 to 0.89 and
their calibrated exchange at 0.90 to 0.91, at or above the threshold. With the tilt the Y film lies
0.09 below in the layered arrangement, more than the untilted uncertainty scale of 0.06 (the error was not recomputed
with the tilt), and 0.014 below in the mixed one, but the Pr
film lies only 0.02 above and the Nd film at most 0.006 above. A lanthanide-rich film lies lower:
LaSm$_2$Ni$_2$O$_7$ at the $c$ of the Eu film has 0.83, and LaY$_2$Ni$_2$O$_7$ at the $c$ of the Y film
0.79, 0.06 and 0.10 below the threshold.

The description by fixed moments also reaches its limit in these films. In the Y film at ambient
pressure and at 15~GPa, and in the Dy film, the Ni next to the small ions can lose its moment at a lower
cost than aligning the two planes (17 and 12~meV below the full-moment parallel state at ambient
pressure); in the antiparallel state the moment is robust. Read as an exchange, that state would put
both films further below the threshold, at 0.81 and 0.83. In the Eu film it lies 9~meV above the
full-moment state, and in the Sm film, the RIXS reference film and bulk at 18~GPa it lies 24~meV or more
above. Within the series it appears only in the films below the cut, which may mark their place below the
cut or may follow from imposing their anomalous $c$.

Finally, the Osada La film loses its onset for a reason outside any calculation here, and Osada
\emph{et al.}\ say the same may apply to the Y film \cite{osada2026}. Two observations bear on it: the
spread of Ni levels that mixing La and $Ln$ creates does not follow the onset, and the three substituted films
below the 30~K cut are the three whose $c$ departs from the trend of the others. Whether the exchange
accounts for the placement of the Eu, Dy and Y films below the 30~K cut is therefore open; the Eu and Dy films have
onsets, at 10 and 20~K.

\section{Chemical against physical pressure in the exchange}\label{S-s:chem}

The two parts of this paper explain different parts of the fall of the exchange along the lanthanide
series. Pressure shortens the inner apical bond and shrinks $\ap$; both raise the calibrated exchange,
from 0.77 of the RIXS reference film for bulk at ambient pressure to 0.96 at 18~GPa. In \LNO\ at
$\ap=3.75$~\AA\ a shorter $c$ alone lowers it, to 0.90 at the $c$ of the Y film, because the $+U$ part
falls (to 0.67) faster than the cluster part rises (to 1.15). With the small ion in place the cluster
part does not rise, 0.99, the $+U$ part is 0.73, and the Y film comes to 0.85. Of the fall from 1 to
0.85, two thirds are present without the small ion and come from a short $c$ at a fixed in-plane
lattice through the $+U$ energy, the least secure part of the estimate. One third comes from the
bilayer that the small ion fails to compress, which is the structural result of Sec.~\ref{sec:struct}.

\section{The exchange as a line in two variables}\label{S-s:line}

\begin{figure}[h]
\centering
\includegraphics[width=0.80\linewidth]{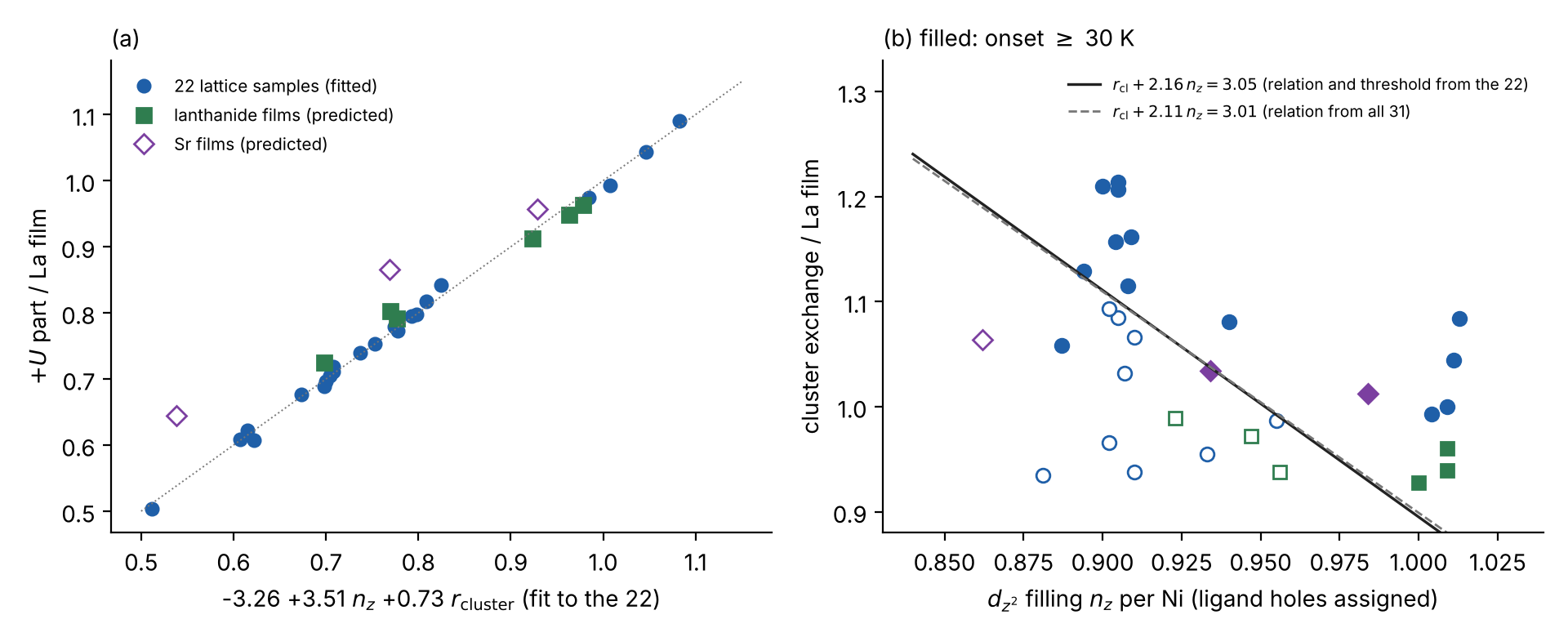}
\caption{(a) The $+U$ energy of the 31 samples against the relation in the effective $\dz$ filling $n_z$
and the cluster exchange fitted to the 22 lattice samples alone; the nine films are predictions. (b) The
samples in the plane of the two variables. Filled symbols have an onset of 30~K or more. Solid line: the
threshold with the $+U$ part replaced by the relation, both from the 22 lattice samples. Dashed: the
relation fitted to all 31 samples.}
\label{S-fig:line}
\end{figure}

What the $+U$ part measures beyond the superexchange can be read from the numbers: it is the loss of
$\dz$ electrons. Fitted to the 22 lattice samples, $r_{+U}=-3.26+3.51\,n_z+0.73\,r_{\rm cluster}$ gives
the $+U$ part of the six lanthanide films to 0.03 (Fig.~\ref{S-fig:line}a); the three Sr films lie 0.03 to
0.10 above it. With the $+U$ part replaced by this fit, the threshold is a line,
$r_{\rm cluster}+2.16\,n_z=3.05$ (Fig.~\ref{S-fig:line}b); fitted to all 31 and rounded, it is
$r_{\rm cluster}+2.1\,n_z=3.0$, the line used for the recorded predictions. Either line misplaces two of
the 31 samples, the film on NdGaO$_3$ at 20~GPa and the Sr film at $x=0.21$, and with each series held
out it misplaces 4 of 32 (3 of 31; Table~\ref{S-tab:loso}). In this form the hypothesis needs no
magnetic calculation: an onset of 30~K or more requires a strong superexchange through the apical oxygen
together with a high $\dz$ filling. It is the same hypothesis in other variables and not a further test,
since for the 22 lattice samples all three quantities are smooth functions of $\ap$ and $c$. The tilt
moves the two variables in opposite directions, and in 24-atom models of the RIXS reference and Y films
the relation predicts the change of the $+U$ energy as $-11$ and $+7$~meV where the calculation gives
$-10$ and $-1$~meV. With the tilt correction the line does worse: it misplaces 3 of 31 with the
threshold on the 22 (the Sm film added) and 6 with each series held out.

\section{What sets the size of \texorpdfstring{$\Tc$}{Tc}}\label{S-s:size}

\begin{figure}[h]
\centering
\includegraphics[width=0.86\linewidth]{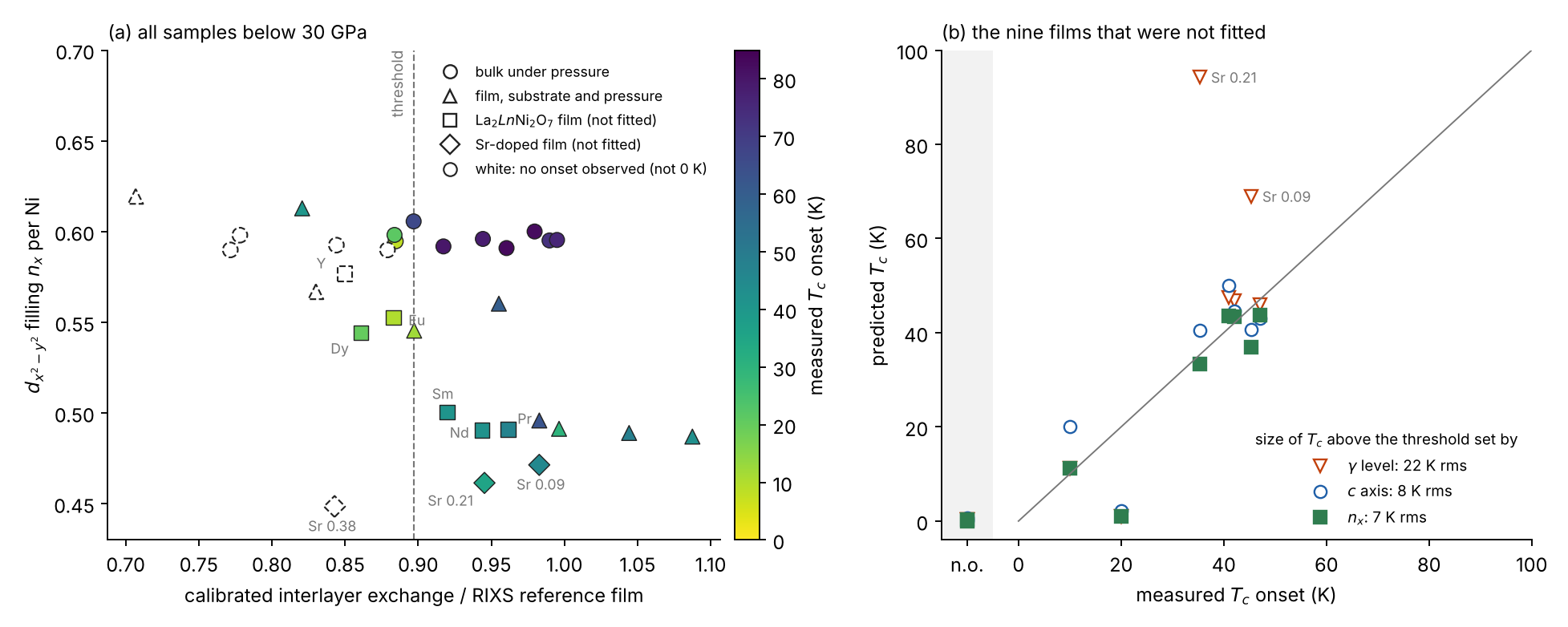}
\caption{(a) The 31 samples by calibrated interlayer exchange and $\dx$ filling; colour is the measured
onset, and samples with no onset observed are white with a dashed outline (not coloured as 0~K). (b)
The nine films that were not fitted, measured against predicted, with the size of $\Tc$ above the
threshold set by the position of the bonding $\dz$ band (marked ``$\gamma$ level'' in the legend), by $c$, or by $n_x$; films with no onset
observed are drawn in the n.o. column, not at 0~K.}
\label{S-fig:map}
\end{figure}

If the exchange decides whether a sample has an onset of 30~K or more, something else decides how high.
We fitted $\Tc=S(r)\max(0,T_0+s\,y)$ to the 22 lattice samples, with $S(r)$ a step in the calibrated exchange $r$ (0 below a threshold and 1 above it), $y$ one further variable, and the position of the step, the offset $T_0$ and the slope $s$ as fitted parameters, and predicted the nine films of the original test without
refitting (Fig.~\ref{S-fig:map}).

\emph{How non-detections enter.} A condition with no onset observed enters the fit and its rms error
as 0~K. The model is clipped at zero and multiplied by the step, so a non-detected condition predicted
below the threshold contributes nothing, and one predicted above it contributes its full predicted
value, although its true onset could lie anywhere below the lowest temperature measured. Of the six
non-detections among the 22, only bulk \LNO\ at 8.4~GPa is predicted above zero (9~K with $y=n_x$, the effective $\dx$ filling per Ni, and 14~K with $y=c$). Table~\ref{S-tab:rms} gives the rms over all conditions, over those with an onset, and
over the non-detections; among the nine films the two non-detections, the Y film and the Sr film at
$x=0.38$, are predicted below 1~K.

\emph{Non-detections as upper bounds.} The binary analysis of the main text needs only the class of a non-detection,
but a fit in temperature has to say where its onset lies, and 0~K is one choice. As a sensitivity test we refitted
both models with every non-detection treated as an upper bound at the lowest temperature measured, $T_f$: it
contributes the excess of the prediction over $T_f$, and nothing if the prediction lies below. Not every source states
$T_f$, so we used a common floor of 2, 5, 10 and 20~K (\texttt{analysis/size\_censored.py}). The fitted step stays at
0.897 ($y=n_x$) and 0.891 ($y=c$), $T_0$ moves by at most 0.25~K and the slope by at most 0.4\%, and the predictions for
the nine films change by at most 0.2~K. The rms over the conditions with an onset is unchanged (14.7 and 14.8~K), and
that over the six non-detections falls from 3.7 and 5.6~K to zero at a floor of 10~K ($n_x$) or 20~K ($c$), since only
bulk \LNO\ at 8.4~GPa is predicted above zero (9 and 14~K). The fits, and the forecasts of Sec.~\ref{S-s:forecast} that
use them, do not depend on how the non-detections enter.

With $y=n_x$ the fit gives 12.7~K rms on the 22 samples and 7~K on the nine films; $c$ in place of
$n_x$ does as well (12.9 and 8~K), and the position of the $\dz$ bonding band fails on the Sr films. One
measurement separates the first two. The Sm and Nd films reach 67 to 73~K at 12 to 16~GPa, and pressure
does not change the filling of such a film (0.495 and 0.494 for LaSm$_2$Ni$_2$O$_7$ at the ambient and
16~GPa lattices). The fit with the filling therefore gives 47~K, 20~K below the measurement, and the fit
with $c$ gives 63~K. Within a film on \SLAO\ pressure raises $\Tc$ without changing the filling, so the
filling is not what sets the size of $\Tc$ there, or not alone. This fit is a separate model output
from the threshold, and it is not constrained to stay above 30~K for a sample the threshold places
above; Sec.~\ref{S-s:forecast} explains how that bears on the scoring of recorded prediction (ii).

\begin{table}[h]
\centering
\caption{Rms error (K) of the two fits for the size of $\Tc$, with non-detections entered as 0~K, split
by whether an onset was observed. Number of conditions in brackets.}
\label{S-tab:rms}
\small
\begin{tabular}{lcccc}
\toprule
 & \multicolumn{3}{c}{22 lattice samples (fitted)} & nine films (predicted)\\
$y$ & all (22) & onset (16) & no onset (6) & all (9) / onset (7)\\
\midrule
$n_x$ & 12.7 & 14.7 & 3.7 & 7.1 / 8.1\\
$c$ & 12.9 & 14.8 & 5.6 & 8.0 / 9.0\\
\bottomrule
\end{tabular}
\end{table}

\section{Recorded predictions and further forecasts}\label{S-s:forecast}

\subsection{As recorded}\label{S-s:recorded}

Three predictions for samples not yet measured were fixed from untilted cells on 30 November 2026,
before the calculations that check them, and are judged as written in that record (main text, Data availability).
In the record, a sample ``superconducts'' when its onset is 30~K or more. Versions revised after the
record, with the tilt, are in Sec.~\ref{S-s:revised}; a future measurement can refute a recorded version
while remaining compatible with its revision, and the record is what decides whether the method
predicted. The predictions and their failure criteria are given below as in the first version of this paper.

\emph{(i) The Y film under pressure.} Recorded: an onset at 6 to 9~GPa (up to 13~GPa within the
error), superconducting at 15 and 20~GPa, and 70 to 90~K there. Refuted if there is no onset of 30~K or
more at 15 to 20~GPa; weakened if the onset at 20~GPa is below 50~K. The trend in $c/a$ of
Ref.~\cite{osada2026} would make the Y film the lowest of the series under pressure.

\emph{(ii) The Sr film at $x=0.38$ under pressure.} Recorded: the film, which has no onset at ambient
pressure, superconducts again from between 7 and 18~GPa and is decided superconducting at 20 to
25~GPa; its onset at 20~GPa is 26 to 28~K if the $\dx$ filling sets the size of $\Tc$ and 47 to 57~K if
$c$ does, and the measured value picks between them. Refuted if there is no superconducting onset up to
25~GPa.

The record holds two outputs of different kinds, and on one branch they disagree at 20~GPa. The switch,
a threshold in the calibrated exchange, is a classification and the only part with a refutation
criterion; since the record defines superconducting as an onset of 30~K or more, we score ``no
superconducting onset'' against that endpoint. The size of $\Tc$ comes from a separate fit
(Sec.~\ref{S-s:size}) that is not constrained to stay above 30~K, and the record calls it not
established; it is not scored pass or fail. A film with a 27~K onset at 20~GPa and no onset of 30~K or
more up to 25~GPa would therefore refute the recorded switch, while agreeing with the filling branch of
the size fit and disfavouring the $c$ branch; a 27~K onset at 20~GPa followed by 30~K or more by 25~GPa
would not refute it. We fixed this reading on 9 December 2026, in the first revision of this paper and before any
measurement of the film under pressure, in the dated file of later checks; the recorded text is unchanged.

\emph{(iii) A La film on a tighter substrate.} Recorded: a La film at $\ap=3.69$ to 3.72~\AA\ is
superconducting, with an onset no higher than that of a film on \SLAO\ of the same growth, because
compression in the plane alone lengthens $c$ and moves electrons into $\dz$. Refuted if the film does
not superconduct (with its oxygen content verified) or its onset exceeds that of a companion film on
\SLAO\ by more than 10~K. The common expectation that more compressive strain raises $\Tc$ predicts the
opposite.

\subsection{Revised after the record}\label{S-s:revised}

The recorded versions above decide whether the method predicted. The versions below were revised after the record
with the tilt and are given separately.

\emph{(i) The Y film under pressure.} With the tilt of the Y film (whose angle falls only from 12.9 to
9.8$^\circ$ between 0 and 20~GPa): an onset of 30~K or more from 13 to 16~GPa against the untilted
threshold (7 to 24~GPa within the error), or from 12 to 14.5~GPa against the threshold of the fully
tilted set; at 20~GPa the film is above the line by 0.03 to 0.07, inside or at the edge of the error of
0.06; once on, 60 to 90~K. These numbers are for the layered arrangement; in the mixed one the tilted
film starts 0.014 below the threshold at ambient pressure, and would cross earlier (not computed under
pressure). Refuted by: no onset of 30~K or more up to 25~GPa. An onset of 30~K or more at 15 to 20~GPa
confirms both versions; none there refutes the recorded one and leaves the revised one open up to
25~GPa. The Ni next to Y can lose its moment at a cost below that of aligning the two planes at ambient
pressure and at 15~GPa, so the exchange between fixed moments is at the limit of its meaning in this
film.

\emph{(ii) The Sr film at $x=0.38$ under pressure.} Not revised. It was not recomputed with a tilt; if
the film keeps one like that of the RIXS reference film, the crossing moves later by up to 7~GPa. With
Sr placed explicitly its exchange at ambient pressure is 0.77 instead of 0.84, which would also move the
crossing later (not computed under pressure). The recorded size of $\Tc$ at 20~GPa, 26 to 28~K with the
filling and 47 to 57~K with $c$, comes from the fits of Sec.~\ref{S-s:size}.

\emph{(iii) A La film on a tighter substrate.} Not revised.

\subsection{Further predictions, not recorded}

Films with more of the small ion lose their onset although $c$ keeps shortening: for
La$_{3-x}$Sm$_x$Ni$_2$O$_7$ on \SLAO\ the calibrated exchange is 0.92, 0.83 and 0.73 of the RIXS
reference film at $x=1$, 2 and 3, and 0.82 for Nd$_3$Ni$_2$O$_7$ (at $x=3$ and for Nd$_3$Ni$_2$O$_7$
with the tilt in both parts, at $x=2$ in the $+U$ part only); it crosses the threshold at $x=1.3$ (0.9
to 1.7). Electron doping of the film on \SLAO\ at a fixed lattice separates the filling from $c$: with
0.10 and 0.20 added electrons per formula unit $n_x$ rises by 0.033 and 0.063 and the exchange stays at
1.02 to 1.03; if the filling sets the size of $\Tc$ the onset rises by 12 and 22~K, and if $c$ does, it
does not change.

\section{The tests with each series held out}\label{S-s:loso}

This section holds the tables behind the held-out test of Sec.~\ref{sec:lattice} and Fig.~\ref{fig:three}c.
For a candidate variable we place a single threshold on all series but one, predict the series held
out, and repeat for each of the eight series. The threshold learned is the mean of the cuts that
misplace the fewest samples of the seven training series. The series range from one to eight
conditions, so we give two summaries (Table~\ref{S-tab:loso}): the pooled number of conditions misplaced,
which weighs a series by its number of points, and the mean over the eight held-out series of the
fraction misplaced, which weighs each series once, so that a long pressure sweep does not count for more
because more points were reported. Table~\ref{S-tab:loso_detail} lists, for each held-out series, the
threshold learned and the conditions misplaced.

\begin{table}[h]
\centering
\caption{Conditions misplaced with each series held out (onset of 30~K or more), per series for the 32
conditions, then pooled and as the mean error rate per series, for the 32 and for the 31 without the
Osada La film. The number in brackets after each series is its number of conditions $n$. Columns: calibrated exchange (cal.; weight fixed by RIXS, not refitted); the same with the tilt correction, lanthanide films layered (lay.) or mixed (mix.); the line in cluster exchange and $n_z$; $\ap$ alone; the
best straight line in $(\ap,c)$; $c/\ap$; $c$ alone; an onset of 30~K or more predicted for every
condition. Sr films as a compensated charge; with explicit Sr the tilted columns become 7 and 4 of 32
(6 and 3 of 31) (Sec.~\ref{S-s:tilt}). LAO: LaAlO$_3$; NGO: NdGaO$_3$; SLAO: \SLAO.}
\label{S-tab:loso}
\footnotesize
\setlength{\tabcolsep}{2pt}
\resizebox{0.75\linewidth}{!}{\begin{tabular}{lccccccccc}
\toprule
 & & \multicolumn{2}{c}{tilted} & & & & & & all\\
held out ($n$) & cal. & lay. & mix. & line & $\ap$ & $(\ap,c)$ & $c/\ap$ & $c$ & $\geq$30~K\\
\midrule
bulk \LNO{} (8) & 0 & 0 & 0 & 0 & 0 & 1 & 4 & 4 & 4\\
bulk La$_2$PrNi$_2$O$_7$ (5) & 1 & 0 & 0 & 0 & 0 & 2 & 3 & 3 & 2\\
\LNO\ films, LAO, NGO (4) & 1 & 1 & 1 & 1 & 1 & 1 & 2 & 2 & 2\\
(La,Pr) film, SLAO, 0--13~GPa (3) & 0 & 0 & 0 & 0 & 0 & 0 & 0 & 3 & 0\\
La$_2$PrNi$_2$O$_7$ film, LAO (1) & 1 & 0 & 0 & 1 & 0 & 1 & 1 & 0 & 1\\
(La,Pr) film, SLAO, 63~K (1) & 0 & 0 & 0 & 0 & 0 & 1 & 0 & 1 & 0\\
lanthanide films (7) & 1 & 3 & 2 & 1 & 4 & 4 & 3 & 5 & 4\\
Sr films (3) & 0 & 0 & 0 & 1 & 1 & 1 & 1 & 2 & 1\\
\midrule
pooled, 32 & 4 & 4 & 3 & 4 & 6 & 11 & 14 & 20 & 14\\
mean rate per series, 32 (\%) & 20 & 8 & 7 & 22 & 14 & 46 & 42 & 62 & 41\\
pooled, 31 & 3 & 3 & 2 & 3 & 5 & 9 & 13 & 22 & 13\\
mean rate per series, 31 (\%) & 18 & 7 & 5 & 20 & 14 & 33 & 41 & 79 & 40\\
all 32 fitted at once & 3 & 3 & 3 & 2 & 6 & 5 & 11 & 12 & 14\\
\bottomrule
\end{tabular}}
\end{table}

\begin{table}[h]
\centering
\caption{The test with each series held out, in detail (32 conditions, onset of 30~K or more). For each
series: the number of conditions $n$, the threshold learned on the other seven series (the mean of the
cuts that misplace the fewest training conditions; an onset is predicted above it for the exchange and
below it for $\ap$), and the conditions of the held-out series that are misplaced. Calibrated exchange:
weight fixed by RIXS, untilted cells. Tilted: the same with the tilt correction of
Sec.~\ref{S-s:tilt}, lanthanide films layered. The lanthanide series includes the Osada La film; the
last row repeats the totals without it. LAO: LaAlO$_3$; NGO: NdGaO$_3$; SLAO: \SLAO. Script and output:
\texttt{analysis/loso\_detail.py}.}
\label{S-tab:loso_detail}
\footnotesize
\setlength{\tabcolsep}{4pt}
\resizebox{\linewidth}{!}{\begin{tabular}{lcccccc}
\toprule
 & & \multicolumn{2}{c}{calibrated exchange} & \multicolumn{2}{c}{tilted} & $\ap$ (\AA)\\
held out & $n$ & threshold & misplaced & threshold & misplaced & threshold, misplaced\\
\midrule
bulk \LNO{} & 8 & 0.900 & -- & 0.875 & -- & 3.761, --\\
bulk La$_2$PrNi$_2$O$_7$ & 5 & 0.907 & La$_2$PrNi$_2$O$_7$ 12~GPa & 0.878 & -- & 3.762, --\\
\LNO\ films, LAO, NGO & 4 & 0.899 & \LNO/NGO 20~GPa & 0.878 & \LNO/NGO 20~GPa & 3.761, \LNO/NGO 20~GPa\\
(La,Pr) film, SLAO, 0--13~GPa & 3 & 0.899 & -- & 0.878 & -- & 3.761, --\\
La$_2$PrNi$_2$O$_7$ film, LAO & 1 & 0.891 & La$_2$PrNi$_2$O$_7$/LAO & 0.878 & -- & 3.761, --\\
(La,Pr) film, SLAO, 63~K & 1 & 0.899 & -- & 0.878 & -- & 3.761, --\\
lanthanide films & 7 & 0.899 & La & 0.883 & Nd, Sm, La & 3.761, Eu, Dy, Y, La\\
Sr films & 3 & 0.899 & -- & 0.878 & -- & 3.761, Sr 0.38\\
\midrule
total of 32 & & & 4 & & 4 & 6\\
31, without the Osada La film & & & 3 & & 3 & 5\\
\bottomrule
\end{tabular}}
\end{table}

\section{Other onset cuts}\label{S-s:cuts}

Table~\ref{S-tab:cuts} repeats the test on the 32 conditions for cuts at 5, 15, 25, 30 and
45~K. The cut at 5~K separates the conditions with a reported onset, the lowest of which is 8~K, from the
non-detections. A non-detection belongs to the class below a cut only if the measurement went below that cut, so we
compiled how far down each of the nine was followed. The Sr film at $x=0.38$ was measured from 200 to 2~K
\cite{hao2025}. For bulk \LNO\ the resistance curves reach
2~K, the temperature whose resistance the source uses to define the midpoint of a transition \cite{li2025nsr}: at
ambient pressure in one run, and at 4.2, 5.6 and 6.2~GPa, on either side of our condition at 4.9~GPa, in two others;
the condition at 8.4~GPa is a label and not a curve (Sec.~\ref{S-s:runs}). For the
other five the source does not state the floor and we read it from the published curves, which all extend to about
2~K: bulk La$_2$PrNi$_2$O$_7$ at ambient pressure (Fig.~3a of Ref.~\cite{wang2024}), the \LNO\ films on LaAlO$_3$ and
NdGaO$_3$ at ambient pressure (Fig.~2c,e of Ref.~\cite{commphys2025}; the pressure runs of that work stop at 4.2~K),
and the Y and La films of the lanthanide series (Fig.~2b of Ref.~\cite{osada2026}). Eight of the nine non-detections were
therefore followed below 5~K, and the row tests ``onset of 5~K or more'' and not ``any onset'', since an onset below
about 2~K is not excluded. The ninth, bulk \LNO\ at 8.4~GPa, is not a documented non-detection. With it left out the
denominator is 31 and the counts with each series held out are 3, 5, 3, 5 and 8 for the five columns of
Table~\ref{S-tab:cuts}, against 4, 8, 6, 7 and 9 of 32; with it relabelled as an onset they are the same 3, 5, 3, 5 and
8 of 32. The same compilation documents
the primary endpoint: the eight measured non-detections were followed far below 30~K.

Cuts at 25 and 30~K lie in the gap of the measured onsets and give the same counts. At 15~K the Dy
film and bulk La$_2$PrNi$_2$O$_7$ at 8~GPa (20 and 21.4~K) change class, and at 45~K six conditions with
onsets of 30 to 42.8~K do. No variable is best at every cut. With each series held out, the untilted
exchange misplaces 4 at 5~K against 7 for $\ap$; at 15~K the exchange in its three forms and $\ap$
misplace 7 or 8; at 45~K the tilted exchange misplaces 5, $c$ 7 and the untilted exchange 9. The
31-condition counts are in \texttt{analysis/loso\_detail.txt}. The endpoint of 30~K was not chosen by these counts: it lies in the gap, where every cut gives the same classes.

\begin{table}[h]
\centering
\caption{Other cuts in the onset. Each entry: conditions misplaced with the threshold from the 22 lattice
samples (22 + ten films) / with the best threshold on all 32 / with each series held out (32 conditions). Calibrated:
untilted; tilted: with the tilt in every sample; line: cluster exchange and $n_z$. Script:
\texttt{analysis/loso\_detail.py}.}
\label{S-tab:cuts}
\footnotesize
\setlength{\tabcolsep}{2pt}
\resizebox{0.75\linewidth}{!}{\begin{tabular}{lccccc}
\toprule
cut & calibrated & tilted & line & $\ap$ & $c$\\
\midrule
5~K & 1+2/3/4 & 1+4/4/8 & 1+3/3/6 & 1+3/4/7 & 6+3/8/9\\
15~K & 3+3/5/8 & 2+3/5/7 & 2+2/4/7 & 1+4/5/8 & 5+6/11/18\\
25~K & 2+1/3/4 & 1+3/3/4 & 1+2/2/4 & 1+5/6/6 & 6+6/12/20\\
30~K & 2+1/3/4 & 1+3/3/4 & 1+2/2/4 & 1+5/6/6 & 6+6/12/20\\
45~K & 3+4/6/9 & 2+2/4/5 & 2+3/5/7 & 2+8/7/12 & 3+3/6/7\\
\bottomrule
\end{tabular}}
\end{table}

\subsection{Two bulk labels that depend on the run of their source}\label{S-s:runs}

The compilation of the lowest temperatures showed that two labels depend on the run of their source. Reference~\cite{li2025nsr} reports five
resistance runs on bulk \LNO. Our set takes the lattices at 4.9 and 8.4~GPa from its diffraction table and labels both
``no onset'', and takes 10.6~GPa with an onset of 8~K; these are the labels of run 1, the run that spans the whole
pressure range, which has its first resistance drop at 10.6~GPa and no curve between 0.9 and 10.6~GPa. At 4.9~GPa the
label is supported by curves without a drop at 4.2, 5.6 and 6.2~GPa in two other runs. At 8.4 and 10.6~GPa it is not:
in the phase diagram of the same work run 2 has an onset of about 71~K at 8.3~GPa and 74~K at 10.0~GPa, and run 4
about 51~K at 10.9~GPa (read from its Fig.~4). The two conditions are thus in the class below 30~K by the choice of
run. Table~\ref{S-tab:bulkruns} repeats the held-out test with 8.4~GPa relabelled as an onset of 30~K or more, with both
relabelled, and with both left out. The order of the variables is the same in every case: the exchange with the tilt
and the films mixed misplaces the fewest (7 to 10\% per series), $\ap$ lies at 14 to 33\%, and $c$ stays the worst.
With both relabelled the tilted exchange with the films layered rises to 25\%, above the untilted exchange. The
comparison of the Sm film does not rest on these two conditions: without them bulk La$_2$PrNi$_2$O$_7$ at 8~GPa, the
La$_2$PrNi$_2$O$_7$ film on LaAlO$_3$ and the Osada La film still lie above it with onsets under 30~K
(Sec.~\ref{S-s:tilt}). The numbers of the paper keep the labels of run 1.

\begin{table}[h]
\centering
\caption{The held-out test of Table~\ref{S-tab:loso} against the labels of the two bulk \LNO\ conditions whose onset
depends on the run of Ref.~\cite{li2025nsr}. Each entry: conditions misplaced with each series held out, and in
brackets the mean error rate per series (\%). Columns as in Table~\ref{S-tab:loso}; $n$, number of conditions. Script:
\texttt{analysis/loso\_bulk\_runs.py}.}
\label{S-tab:bulkruns}
\footnotesize
\setlength{\tabcolsep}{4pt}
\begin{tabular}{lccccccc}
\toprule
 & & & \multicolumn{2}{c}{tilted} & & & all\\
labels of the two conditions & $n$ & cal. & lay. & mix. & $\ap$ & $c$ & $\geq$30~K\\
\midrule
as in the paper (run 1) & 32 & 4 (20) & 4 (8) & 3 (7) & 6 (14) & 20 (62) & 14 (41)\\
8.4~GPa as an onset & 32 & 5 (21) & 6 (13) & 4 (8) & 8 (18) & 20 (72) & 13 (40)\\
8.4 and 10.6~GPa as onsets & 32 & 6 (22) & 7 (25) & 5 (10) & 10 (33) & 19 (57) & 12 (38)\\
both left out & 30 & 4 (20) & 4 (9) & 3 (7) & 7 (17) & 19 (73) & 12 (39)\\
\bottomrule
\end{tabular}
\end{table}

\clearpage
\restoregeometry
\twocolumn
\setlength{\parskip}{0pt}
\bibliographystyle{apsrev4-2}
\bibliography{nickelate_prb}
\end{document}